\documentclass[11pt]{article}
\usepackage{amsthm,amsmath,amssymb}
\usepackage[margin=1in]{geometry}
\usepackage{graphicx}
\usepackage{natbib}
\usepackage[hidelinks,breaklinks,hypertexnames=False]{hyperref}

\newtheorem{theorem}{Theorem}[]

\newtheorem{remark1}[theorem]{Remark}
\newenvironment{remark}{\begin{remark1} \rm}{\end{remark1}}

\DeclareMathOperator{\E}{\mathop{}\mathbb{E}}
\DeclareMathOperator{\var}{Var}
\renewcommand{\epsilon}{\varepsilon}
\renewcommand{\phi}{\varphi}

\title{\vspace{-.55in}Measuring the calibration of non-binary ratings}
\author{Bhaktipriya Radharapu, Evangelia Spiliopoulou, Mark Tygert,
and Adina Williams}
\date{\today}

\begin{document}

\maketitle

\begin{abstract}
Many systems of ratings or gradings allow values other than only the 0 and 1
of binary ratings. Likert scales (integer values) and continuous ranges
are common scales for ratings, for example. The divergence or similarity
between responses from a large language model (LLM) and the ground truth
typically yields results on a continuous range, not limited to 0 and 1, too.
Limiting ratings to only 0 and 1 is standard in classical conceptions
of ``calibration,'' so they clearly require some extensions to handle
the many applications in which ratings are not necessarily binary.
Calibration involves estimates of confidence in the ratings, such as those 
that a machine-learned model like an LLM can easily provide.
Cumulative statistics developed for assessing the calibration
of confidence levels for binary ratings turn out to extend
to assessing the calibration of confidence in such non-binary ratings.
In the binary case, a confidence of $x$\% (where $x$ is an arbitrary number
from 0 to 100) is perfectly calibrated
when $x$\% of the associated ratings are correct and the rest are incorrect.
Calibration of non-binary ratings can be defined similarly,
based on any function measuring the divergence or difference between ratings.
Recently developed cumulative methods can then measure such calibration,
via graphs and statistics summarizing the graphs into scalar metrics.
\end{abstract}


\vspace{.25in}

\section{Introduction}
\label{intro}

\subsection{The need for non-binary ratings}

Assessing the calibration of probabilistic predictions refers to measuring
how well observed outcomes match the corresponding predicted probabilities.
For instance, for perfectly calibrated predictions it should actually rain
on 70\% of days predicted to have a 70\% chance of rain
(and it should not rain on the remaining 30\%).
In the case that the outcomes are binary, taking values 0 or 1 only
(for example), calibration is classical;
see, for example, the textbook of~\cite{wilks}.
The outcomes are binary for weather predictions
if on any given day it either rained or it did not.
Yet rain comes in different levels --- mist, sprinkles, light rain,
moderate rain, heavy rain --- that might be hard to threshold to only either
``it did rain'' or ``it did not rain.''
The present paper assesses calibration with such non-binary ratings.

In fact, ratings in various settings may take values other than the extremes.
Ratings of content on social media might be ``obscene'' or ``not obscene,''
but there can also be a middle ground, such as
``borderline, marginally, or debatably obscene,'' ``hard to say,''
or ``controversial yet still acceptable.'' In such a case,
ratings would naturally classify into an ordinal 3-point Likert scale
($-1$, 0, or 1, say). Analogously, many ratings in many domains
come on 5-point Likert scales ($-2$, $-1$, 0, 1, 2; or 1, 2, 3, 4, 5),
which are also known as ``the'' Likert scale due to its popularity.
And modern technology allows the collection of ratings along
a continuous scale, say any real number between 0 and 1 set by a slider.

\subsection{The practicality of estimating confidence in non-binary ratings}

The present paper can assess the calibration of data
for which each example consists of a predicted probability
--- also known as a ``confidence level'' --- paired with an observed response,
where both the probability and the response range from 0 to 1 (inclusive).
The observed response measures the similarity between two ratings,
often between an observed rating and a ground-truth rating.
The proposed scheme directly uses the continuous value of the difference
between the observed response and the associated level of confidence.
The confidence associated with each example from the data
can come from a machine-learned model and is easy to assign
via a large language model (LLM), for instance.

One use is to compare ratings from an LLM to ground truth obtained from humans.
Asking the humans to assign confidences is often cumbersome or impractical,
yet asking an LLM to assign confidences
is typically relatively easy and less resource-intensive.
The estimates of confidence can come from the same LLM assigning the rating
(``self-confidence'') or can come from a separate LLM that judges the rating
of the other LLM given the other LLM's chain-of-thought or other rationale
for its rating. The response can then be the divergence or similarity
between the LLM's rating and the ground truth, with the confidence level
being a separate number paired with the corresponding rating and response.

Note that the present paper uses the terms,
``confidence'' and ``confidence level,''
without reference to the use of the terms in significance testing
or hypothesis testing from classical statistics.
Instead, this paper uses the terms,
``significance'' and ``significance level,''
when referencing the use of the terms in significance testing.
(In classical significance and hypothesis testing,
``confidence level'' refers to the ``significance level'' subtracted from 1.)

\subsection{Structure of the solution discussed here}

This introductory section proceeds in Subsection~\ref{thresholding}
by dispensing with what could seem to be an obvious solution
--- thresholding to reduce the non-binary problem to the binary case.
The following subsection, Subsection~\ref{prior_work},
then distinguishes between the plentiful prior work on quantifying uncertainty
due to aleatoric (purely statistical) variations and the lack of prior work
on calibrating confidence defined by epistemic errors in non-binary ratings.
The works treating statistical variations are complementary,
treating a problem that is different from the assessment
of epistemic uncertainty treated in the present paper.
Subsection~\ref{formality} then formally defines ideal calibration precisely
using conventional mathematical notations.
Subsection~\ref{simplicity} follows, introducing a simple scalar metric
that can measure deviations from perfect calibration in a given data set.
Subsection~\ref{overview} then further elucidates the proposed scalar metric
and overviews corresponding graphical methods and their connections
to the scalar summary statistic.
Finally, Subsection~\ref{outline} outlines the other sections
of the present paper, including Section~\ref{results},
which illustrates the effectiveness of the proposed methods
on several data sets.

\subsection{Thresholding as a reduction to the binary setting}
\label{thresholding}

Of course, assessing calibration of non-binary ratings is always possible
via reduction to binary ratings, setting ratings (or differences in ratings)
on one side of a threshold to 1 while setting ratings (or differences
in ratings) on the other side of the threshold to 0.
The results can change significantly as the threshold varies, however,
and there is no obvious ideal choice for what the threshold should be.
Straightforward thresholding discards information that would otherwise
be available. For example, rain could come in five different levels
--- \{1\}~mist, \{2\}~sprinkles, \{3\}~light rain, \{4\}~moderate rain,
and \{5\}~heavy rain --- in addition to \{0\}~no precipitation.
Labeling differences of 1 or greater as wholly incorrect (0) would regard
exact matches as correct and anything else as completely incorrect,
with no nuance for the magnitude of the incorrectness.
Yet labeling differences of 1 or less as perfectly correct (1) would result
in predictions of adjacent levels of rain being regarded as correct,
with a prediction of no precipitation
being regarded as completely correct even if it actually misted.
Needless to say, more sophisticated thresholding not yet conceived
may also be possible;
for instance, averaging over many thresholds might yield a viable approach.
The present paper avoids thresholding altogether,
while still weighting larger differences between ratings
higher than smaller differences.
For detailed criticism of the use of thresholding to handle non-binary ratings,
see ``Ad hoc correctness thresholding'' in Section~3
of~\cite{huang-li-yu-sesia-hassani-lee-bastani-dobriban},
``Broader applicability'' in Section~5
of~\cite{huang-li-yu-sesia-hassani-lee-bastani-dobriban},
and ``Inconsistency due to correctness thresholding'' in Appendix~E
of~\cite{huang-li-yu-sesia-hassani-lee-bastani-dobriban}.

\subsection{Related yet incomparable prior approaches}
\label{prior_work}

Prior work on assessing the calibration of confidence in non-binary ratings
appears to be severely limited,
aside perhaps from reductions to the binary case via thresholds
(which do not really address the non-binary case in any meaningful sense).
Inter alia, a comprehensive review of assessing the statistical variation
of non-binary ratings is available
from~\cite{huang-li-yu-sesia-hassani-lee-bastani-dobriban},
together with explanations of how assessing statistical variation
is different from assessing confidence levels.
As extensively reviewed
by~\cite{huang-li-yu-sesia-hassani-lee-bastani-dobriban},
many works quantify uncertainty in non-binary ratings
by analyzing statistical variation in the ratings;
however, confidence is a distinct concept for the reasons
summarized below in Appendix~\ref{uncertainty}
and elaborated, for example, by~\cite{fox-ulkumen}.
The present paper is complementary to the literature
on quantifying uncertainty in non-binary ratings
by analyzing their statistical variation;
this paper focuses on assigned confidence levels
rather than on observed statistical fluctuations.
This paper solves a problem that is different from those studied
in the extant literature; this paper considers data in which confidence levels
are given as input in addition to the corresponding non-binary ratings.
Appendix~\ref{uncertainty} elucidates the distinction.
If the reader is unfamiliar with the distinction between confidence level
and statistical variability, then the reader surely will want to consult
Appendix~\ref{uncertainty} first.

\subsection{The formal condition for non-binary ratings
            to be perfectly calibrated}
\label{formality}

Ratings $R$ and $Q$ (where $R$ could be the rating from a machine-learned model
and $Q$ could be the ground truth derived from human raters)
will be called ``perfectly calibrated'' when the expected value $\E[T|S]$
of $T$ conditional on $S$ is equal to $S$ for every possible value of $S$,
where $S$ is the ``score'' or ``confidence level''
and $T$ is the similarity between $R$ and $Q$.
The similarity $T$ between $R$ and $Q$ is defined in terms of a function $d$
that measures the distance, divergence, or difference between $R$ and $Q$
as $T = 1 - d(R, Q)$.
Here, $Q$, $R$, $S$, $T$, and the range of $d$ all take values
in the unit interval $[0, 1]$.
For every single value of the confidence level $S$,
the similarity $T$ is the random variable $T = 1 - d(R,Q)$,
which is the complement of the divergence or difference between $R$ and $Q$.
And perfect calibration is the condition that $\E[T|S] = S$
for every single value of the confidence $S$.
Canonical choices for the function $d$ include the absolute value
$d(R,Q) = |R - Q|$ and the square $d(R, Q) = |R - Q|^2$.

\subsection{A simple statistic assessing deviation from perfect calibration}
\label{simplicity}

In the simplest case, data for assessing deviation from perfect calibration
comes in the form of $n$ ordered pairs
$(S_1, T_1)$, $(S_2, T_2)$, \dots, $(S_n, T_n)$,
where $S_k$ is the confidence level for the rating $R_k$
which defines the similarity $T_k = 1 - d(R_k, Q_k)$
between ratings $R_k$ and $Q_k$ as in the previous subsection.
Each confidence level and similarity is a real number ranging from 0 to 1.
The Kuiper metric proposed below which measures the distance
from perfect calibration is then simply $1/n$ times
the absolute value of the sum of the difference $(S_k - T_k)$,
summed over every index $k$ for which $S_k$ falls in an interval.
The interval is chosen such that the absolute value
of the sum of the differences is greatest.
The reason for restricting to this worst-case interval
is to minimize possible cancellation between positive and negative differences.
Of course, this Kuiper statistic is a real number ranging from 0 to 1,
with 0 indicating that the confidence levels are perfectly calibrated. Indeed,
if the Kuiper metric is 0, then the empirical conditional expected value
\begin{equation}
\E[T\;|\;S = S_k] = \frac{\sum_{j\;:\;S_j = S_k} T_j}{\#\{j : S_j = S_k\}}
= S_k
\end{equation}
for all $k = 1$, $2$, \dots, $n$, where $\#\{j : S_j = S_k\}$ denotes
the number of indices $j$ for which $S_j = S_k$.
In particular, if the confidence levels $S_1$, $S_2$, \dots, $S_n$
are all distinct, then the Kuiper metric is equal to 0
if and only if $T_k = S_k$ for all $k = 1$, $2$, \dots, $n$.
Section~\ref{methods} below analyzes noise and statistical significance
in the Kuiper statistic due to randomness.

\subsection{Overview of the approach of the present paper}
\label{overview}

In plain English, the present paper analyzes as follows the given levels
of confidence in given ratings and the associated ground-truth ratings.
The data comes in the form of estimated confidence levels,
each paired with both an observed rating and a ground-truth rating
(and a weight if the sampling is weighted).
All analysis concerns only the similarity between the observed rating
and the ground-truth rating. The similarity is defined in terms
of any user-specified function measuring (on a continuous scale
normalized to range from 0 to 1) the divergence or difference
between the observed rating and the ground truth. Namely, the similarity
between the observed rating and the ground-truth rating is simply
the divergence or difference between the ratings, subtracted from 1.
So the similarity also ranges from 0 to 1; as the divergence or difference
gets larger, the similarity gets smaller, and as the divergence or difference
gets smaller, the similarity gets larger.

Thus, each estimated confidence level effectively comes paired with
an observed similarity (a real number ranging from 0 to 1) between ratings.
Perfect calibration is when the average of the observed similarities
associated with a given confidence level is equal to the confidence level
(with the ``average'' being the weighted average if the sampling is weighted).
The point of the paper is to assess the difference from perfect calibration.
Unfortunately, real data sets seldom include enough observed similarities
for every given confidence level to average away statistical noise
in the observed similarities. This necessitates averaging away noise
by considering not only each confidence level separately,
but also nearby confidence levels.

To average away noise, the present paper uses cumulative differences
between the similarities and their associated confidence levels,
much like Wiener measure forms Brownian motion from white noise
(or, analogously, cumulative sums form random walks
from independent and identically distributed Bernoulli variates).
For every confidence level, the cumulative difference is the sum
of the differences between the similarities
and their associated confidence levels, summed over all confidence levels
no greater than the single confidence level under consideration;
the present paper considers all possible cumulative differences,
one for each given confidence level.

According to the Fundamental Theorem of Calculus
(or its counterpart for finite differences),
the slope of the graph of such cumulative differences
is the original, un-accumulated difference.
Moreover, the expected value of the slope of a secant line
connecting any two points on the graph is the average difference
between the similarities and their corresponding confidence levels,
averaged over the interval of confidence between the two points.
The law of large numbers guarantees that this slope becomes its expected value
as the two points on the graph get farther apart.
Thus, the slope of the graph of cumulative differences
is just the difference from perfect calibration that the paper aims to measure.

Slope is easy to assess (with quantitative precision) simply
by looking at such a graph.
Furthermore, such a graph displays all at once all possible average differences
between the similarities and their associated confidences,
for all possible intervals over which the average is taken.
The secant line (whose slope is the average difference)
can be drawn between any two points whatsoever on the graph;
the average is taken over the interval of confidences between those two points.
Thus, there is no need to limit consideration
to some specific coarseness of averaging as in methods based on histograms
or kernel density estimation.

The most popular methods based on histograms
are known as ``reliability diagrams,'' which are unfortunately
inherently unreliable, as reviewed by~\cite{brocker},
\cite{brocker-smith}, \cite{wilks}, and others.
Methods based on histograms or kernel density estimation necessarily
require a trade-off between averaging away noise and resolving differences
as a function of the confidence level, as do scalar summary statistics
known as the ``ECE'' or ``ICI'' constructed from reliability diagrams,
as reviewed by~\cite{austin-steyerberg}, \cite{tygert_full}, and others.

In contrast, there are simple scalar statistics due to Kuiper
that summarize how far from flat the graph of cumulative differences gets.
A perfectly flat graph indicates that the calibration is perfect.
The Kuiper metric is an easy-to-understand, reliable measure of miscalibration.
The Kuiper metric is simply the range (the difference
between the maximum vertical coordinate and the minimum vertical coordinate)
of the graph of cumulative differences.
The Kuiper metric is also the absolute value of the total miscalibration,
with the total taken over the interval of levels of confidence
for which the absolute value is greatest,
as elucidated in Subsection~\ref{simplicity} above.
\cite{arrieta-ibarra-gujral-tannen-tygert-xu},
\cite{kloumann-korevaar-mcconnell-tygert-zhao}, and others
have developed the graph of cumulative differences
and its associated Kuiper statistic recently for various applications.
The present paper extends the graph and Kuiper metric
to the assessment of calibration of non-binary ratings.

\subsection{Outline of the present paper}
\label{outline}

The remainder of the paper has the following structure:
Section~\ref{methods} introduces the methods for measuring calibration.
Section~\ref{results} applies the methodology to several data sets
to illustrate the methods and the results they can produce.\footnote{Open-source
software that can automatically reproduce all results reported in the present
paper is available at \url{https://github.com/facebookresearch/nonbin}}
Section~\ref{conclusion} draws some conclusions to complete the discussion.
Appendix~\ref{generalizations} outlines generalizations
to non-numerical ratings.
Appendix~\ref{uncertainty} reviews subtleties with the definition
and interpretation of ``confidence level,''
elaborating the distinction between ``confidence'' and ``variability.''
Appendix~\ref{graphs} presents ten graphs of cumulative differences
for the data set, HelpSteer2,
of~\cite{wang-dong-delalleau-zeng-shen-egert-zhang-sreedhar-kuchaiev}.
Appendix~\ref{additional} displays two further plots about HelpSteer2.
Appendix~\ref{promptapp} details the prompts used
in Subsection~\ref{helpsteer2} and Appendices~\ref{graphs}
and~\ref{additional}.
Appendices~\ref{graphs}, \ref{additional}, and~\ref{promptapp}
complement Subsection~\ref{helpsteer2}.

\section{Methods}
\label{methods}

This section details the methodology of the present paper.
Subsection~\ref{notation} specifies the notation used throughout.
Subsection~\ref{cumstats} reviews and generalizes cumulative statistics.
Subsection~\ref{low-prevalence} proposes re-weighting
when the prevalence of low similarities is low
(similar re-weighting applies if the prevalence of high similarities is low).
Subsection~\ref{softmax} estimates confidence based on the entire distribution
of likelihoods, which is convenient for machine-learned models that construct
the entire distribution explicitly.
Subsection~\ref{post-hoc} proposes a simple multiplicative re-scaling
for improving calibration of a given procedure for generating confidences,
by fitting the multiplicative factor on a training set.

\subsection{Notation}
\label{notation}

This subsection sets notational conventions used throughout the present paper.

Consider predicted probabilities $S_1 < S_2 < \dots < S_m$,
known as ``scores'' or ``estimates of confidence.''
For each predicted probability $S_j$, for $j = 1$, $2$, \dots, $m$,
consider corresponding quantities
$R^{(1)}_j$, $R^{(2)}_j$, \dots, $R^{(n_j)}_j$
and $Q^{(1)}_j$, $Q^{(2)}_j$, \dots, $Q^{(n_j)}_j$
known as ``ratings'' or ``results'';
$n_j$ is the number of times that the score $S_j$ is ``repeated''
in the data, that is, $n_j$ is the number of ``ties'' for the score $S_j$
associated with the ratings.
These latter quantities
$R^{(1)}_1$, $R^{(2)}_1$, \dots, $R^{(n_m - 1)}_m$, $R^{(n_m)}_m$
and $Q^{(1)}_1$, $Q^{(2)}_1$, \dots, $Q^{(n_m - 1)}_m$, $Q^{(n_m)}_m$
can take values of any type
--- numbers, text, graphics, etc.\
--- such that we can assign numbers
$T^{(1)}_1$, $T^{(2)}_1$, \dots, $T^{(n_m - 1)}_m$, $T^{(n_m)}_m$,
ranging from 0 to 1 (inclusive), which measure the similarity
between $R^{(1)}_1$ and $Q^{(1)}_1$, between $R^{(2)}_1$ and $Q^{(2)}_1$,
\dots, between $R^{(n_m - 1)}_m$ and $Q^{(n_m - 1)}_m$,
and between $R^{(n_m)}_m$ and $Q^{(n_m)}_m$, respectively.
(Any measure of difference that ranges from 0 to 1 can be converted
into a measure of similarity by subtracting it from 1.)
If $d$ is a function measuring divergence or difference on a scale from 0 to 1,
then $T^{(1)}_1 = 1 - d\left(R^{(1)}_1, Q^{(1)}_1\right)$,
$T^{(2)}_1 = 1 - d\left(R^{(2)}_1, Q^{(2)}_1\right)$, \dots,
$T^{(n_m - 1)}_m = 1 - d\left(R^{(n_m - 1)}_m, Q^{(n_m - 1)}_m\right)$,
$T^{(n_m)}_m = 1 - d\left(R^{(n_m)}_m, Q^{(n_m)}_m\right)$.
Note that $d$ need not be symmetric; $d(R, Q)$ need not equal $d(Q, R)$.
We consider also corresponding positive real numbers
$W^{(1)}_1$, $W^{(2)}_1$, \dots, $W^{(n_m - 1)}_m$, $W^{(n_m)}_m$,
known as ``weights'' for weighted sampling.
(If the sampling is originally ``unweighted,''
then the weights can be considered to be uniform
--- $W^{(1)}_1 = W^{(2)}_1 = \dots = W^{(n_m - 1)}_m = W^{(n_m)}_m$.
Note also that the condition that the scores be increasing, that is,
$S_1 < S_2 < \dots < S_m$, can be assumed without loss of generality,
as we could always simply sort the scores.)

Examples of suitable choices for
$Q^{(1)}_1$, $Q^{(2)}_1$, \dots, $Q^{(n_m - 1)}_m$, $Q^{(n_m)}_m$ include
being ground-truth ratings (perhaps elicited from humans) while
$R^{(1)}_1$, $R^{(2)}_1$, \dots, $R^{(n_m - 1)}_m$, $R^{(n_m)}_m$
could be results from a machine-learned model.
Ratings could be on ordinal (also known as ``Likert'') scales.
On a 3-point Likert scale, the ratings could be ``safe,''
``borderline or marginally safe (or `hard to say'),'' and ``unsafe.''
(On a binary Likert scale, the ratings could be just ``safe'' and ``unsafe.'')

Perfect calibration means that the expected value of the (weighted) average
of the similarities $T^{(1)}_j$, $T^{(2)}_j$, \dots, $T^{(n_j)}_j$
is equal to the score $S_j$ (where the score is the level of confidence),
for $j = 1$, $2$, \dots, $m$.
In the notation of the following subsection, Subsection~\ref{cumstats},
perfect calibration means that $\E[\tilde{T}_j] = S_j$
for $j = 1$, $2$, \dots, $m$.

\subsection{Cumulative statistics}
\label{cumstats}

This subsection reviews and extends methods introduced
by~\cite{arrieta-ibarra-gujral-tannen-tygert-xu} and others.
The methods are a special case of the cumulative statistics
for paired samples detailed by~\cite{kloumann-korevaar-mcconnell-tygert-zhao}
and~\cite{tygert_biostats}.

First, we calculate the weighted averages
\begin{equation}
\tilde{T}_j = \frac{\sum_{k=1}^{n_j} T^{(k)}_j \cdot W^{(k)}_j}
                   {\sum_{k=1}^{n_j} W^{(k)}_j}
\end{equation}
with
\begin{equation}
T^{(k)}_j = 1 - d\left(R^{(k)}_j, Q^{(k)}_j\right)
\end{equation}
for $k = 1$, $2$, \dots, $n_j$ and $j = 1$, $2$, \dots, $m$.
We also calculate the total weights
\begin{equation}
\tilde{W}_j = \sum_{k=1}^{n_j} W^{(k)}_j
\end{equation}
for $j = 1$, $2$, \dots, $m$.

Then, we form the cumulative differences,
the ordinates (vertical values of a graph)
\begin{equation}
\label{cumsum}
C_k = \frac{\sum_{j=1}^k (\tilde{T}_j - S_j) \cdot \tilde{W}_j}
           {\sum_{j=1}^m \tilde{W}_j}
\end{equation}
for $k = 1$, $2$, \dots, $m$, and set $C_0 = 0$.
We form the accumulated, aggregate weights,
the abscissae (horizontal values of a graph)
\begin{equation}
A_k = \frac{\sum_{j=1}^k \tilde{W}_j}{\sum_{j=1}^m \tilde{W}_j}
\end{equation}
for $k = 1$, $2$, \dots, $m$, and set $A_0 = 0$.

We view the quantities
$Q^{(1)}_1$, $Q^{(2)}_1$, \dots, $Q^{(n_m - 1)}_m$, $Q^{(n_m)}_m$
and $R^{(1)}_1$, $R^{(2)}_1$, \dots, $R^{(n_m - 1)}_m$, $R^{(n_m)}_m$
as random variables, while we view the confidence estimates
$S_1$, $S_2$, \dots, $S_m$, as well as the weights
$W^{(1)}_1$, $W^{(2)}_1$, \dots, $W^{(n_m - 1)}_m$, $W^{(n_m)}_m$
as deterministic, not random. This means that
$T^{(1)}_1$, $T^{(2)}_1$, \dots, $T^{(n_m - 1)}_m$, $T^{(n_m)}_m$
are also random. We assume that the random variables are independent
for different indices, that is, the vector-valued random variables
$\left(Q^{(1)}_1, R^{(1)}_1\right)$, $\left(Q^{(2)}_1, R^{(2)}_1\right)$,
\dots, $\left(Q^{(n_m - 1)}_m, R^{(n_m - 1)}_m\right)$,
$\left(Q^{(n_m)}_m, R^{(n_m)}_m\right)$ are jointly independent.

The expected slope of the graph of $C_j$ versus $A_j$ from $j = k-1$ to $j = k$
is then
\begin{equation}
\label{single}
\frac{\E[C_k - C_{k-1}]}{A_k - A_{k-1}} = \E[\tilde{T}_k] - S_k
\end{equation}
for all $k = 1$, $2$, \dots, $m$.
The right-hand side of~(\ref{single}) is simply the difference
between $\E[\tilde{T}_k]$ and the confidence $S_k$, that is,
the right-hand side is the expected amount of miscalibration at the index $k$.
Thus, {\it the slope of a secant line connecting two distant points
on the graph of $C_j$ versus $A_j$ becomes the average miscalibration between
those two points}. Note that this follows from the law of large numbers,
which is valid even when we do not know the precise probability distributions
used for the expected values.

If the calibration is perfect, then the graph should be close to flat
and horizontal. A measure of deviation from perfect calibration is the range
\begin{equation}
\label{kuiper0}
H = \max_{0 \le k \le m} C_k - \min_{0 \le k \le m} C_k,
\end{equation}
which is also the total miscalibration,
totaled over the interval of indices for which the magnitude
of the total is greatest:
\begin{equation}
\label{kuiper1}
H = \max_{1 \le i \le k \le m} \left|
\frac{\sum_{j=i}^k \sum_{\ell=1}^{n_j} \left(T^{(\ell)}_j - S_j\right)
      \cdot W^{(\ell)}_j}
     {\sum_{j=1}^m \sum_{\ell=1}^{n_j} W^{(\ell)}_j} \right|.
\end{equation}
The conventional name for $H$ is the Kuiper metric.

The following considerations allow the estimation of asymptotic P-values
via the methods of~\cite{tygert_pvals}.
Under the null hypothesis that $\E[\tilde{T}_j] = S_j$
for $j = 1$, $2$, \dots, $m$,
the probability distribution of $H$ approaches the distribution of the range
of a Brownian motion over the unit interval $[0,1]$ as $m$ becomes large,
under the technical assumptions detailed by~\cite{tygert_pvals}.
(The technical assumptions simply guarantee the convergence
of the range of the random walk $C_0$, $C_1$, \dots, $C_m$
to the range of a Brownian motion as $m$ becomes large.
The convergence of a random walk to a time change of a Brownian motion
requires only very weak assumptions on the distribution
of the transition probabilities from $C_k$ to $C_{k+1}$
for $k = 0$, $1$, \dots, $m-1$, such as the maximum normalized weighted
variance tending to 0.)
Normalizing $H$ by the standard deviation of the Brownian motion at time 1
standardizes this distribution to the range of the standard Brownian motion.
Effecting such normalization requires an estimate of the variance of $C_m$
(taking the square root of the variance yields
an estimate of the standard deviation).

An estimate of the variance of $C_m$ under the null hypothesis
that $\E[\tilde{T}_k] = S_k$ for $k = 1$, $2$, \dots, $m$ is
\begin{multline}
\label{variance}
\left(\left(\tilde{T}_1-S_1\right)^2 \left(\tilde{W}_1+\tilde{W}_2\right)^2
     +\left(\tilde{T}_m-S_m\right)^2 \left(\tilde{W}_{m-1}+\tilde{W}_m\right)^2
     \right. \\ \left.
     +\sum_{k=1}^{m-1}
      \left( \tilde{T}_k-S_k-\tilde{T}_{k+1}+S_{k+1} \right)^2
      \left( \tilde{W}_k+\tilde{W}_{k+1} \right)^2\right)
\Biggm/ \left( \,\; 8 \left(\sum_{k=1}^m \tilde{W}_k\right)^2 \;\; \right),
\end{multline}
which includes a factor of 8 in the denominator to compensate
for the numerator having the square of twice the weights in addition
to both the difference $(\tilde{T}_k - S_k)$
and the adjacent difference $(\tilde{T}_{k+1} - S_{k+1})$.
Any linear trend that might occur when there is miscalibration
will cancel in the difference between these adjacent differences.
(The variance of the difference is the sum of the variances,
since the adjacent differences are independent.)

The estimator in~(\ref{variance}) is unbiased when the aggregated weights
are uniform, that is, $\tilde{W}_1 = \tilde{W}_2 = \dots = \tilde{W}_m$,
for then
\begin{multline}
\left(\left(\tilde{T}_1-S_1\right)^2 \left(\tilde{W}_1+\tilde{W}_2\right)^2
     +\left(\tilde{T}_m-S_m\right)^2 \left(\tilde{W}_{m-1}+\tilde{W}_m\right)^2
     \right. \\ \left.
     +\sum_{k=1}^{m-1}
      \left( \tilde{T}_k-S_k-\tilde{T}_{k+1}+S_{k+1} \right)^2
      \left( \tilde{W}_k+\tilde{W}_{k+1} \right)^2\right)
\Biggm/ \left( \,\; 8 \left(\sum_{k=1}^m \tilde{W}_k\right)^2 \;\; \right) \\
= \frac{\left(\tilde{T}_1 - S_1\right)^2 + \left(\tilde{T}_m - S_m\right)^2
       +\sum_{k=1}^{m-1} \left( \tilde{T}_k - S_k
                              - \tilde{T}_{k+1} + S_{k+1} \right)^2}
       {2 m^2}
\end{multline}
and also
\begin{multline}
\label{technical}
\E\left[\frac{\left(\tilde{T}_1 - S_1\right)^2
             +\left(\tilde{T}_m - S_m\right)^2
             +\sum_{k=1}^{m-1} \left(\tilde{T}_k - S_k
                                    -\tilde{T}_{k+1} + S_{k+1}\right)^2}
             {2 m^2}\right] \\
= \frac{\E\left[\left(\tilde{T}_1 - S_1\right)^2\right]
       +\E\left[\left(\tilde{T}_m - S_m\right)^2\right]
       +\sum_{k=1}^{m-1}
        \left( \E\left[ \left( \tilde{T}_k - S_k \right)^2 \right]
             + \E\left[ \left( \tilde{T}_{k+1} - S_{k+1} \right)^2 \right]
               \right)}
       {2 m^2} \\
= \frac{\var\left[\tilde{T}_1\right] + \var\left[\tilde{T}_m\right]
       +\sum_{k=1}^{m-1} \left( \var\left[\tilde{T}_k\right]
                              + \var\left[\tilde{T}_{k+1}\right] \right)}
       {2 m^2}
= \frac{\sum_{k=1}^m \var\left[\tilde{T}_k\right]}{m^2}
= \var\left[C_m\right],
\end{multline}
so that (\ref{variance}) is an unbiased estimator of the variance of $C_m$.
The final equality in~(\ref{technical}) follows from the combination
of~(\ref{cumsum}), the uniformity of the aggregated weights,
$\tilde{W}_1 = \tilde{W}_2 = \dots = \tilde{W}_m$,
and the null hypothesis that $\E[\tilde{T}_k] = S_k$
for $k = 1$, $2$, \dots, $m$.

Plotting at the origin of the graph of $C_j$ versus $A_j$
(for $j = 0$, $1$, $2$ \dots, $m$) an isosceles triangle
whose tip-to-tip height is four times the square root
of the minimum of~(\ref{variance}), (\ref{unbiased}), and~(\ref{unaveraged})
bounds at roughly the 95\% confidence level how much an individual $C_j$ can
be expected to deviate from 0 under the null hypothesis of perfect calibration.
The null hypothesis of perfect calibration is $\E[\tilde{T}_j] = S_j$
for $j = 1$, $2$, \dots, $m$. This visual display of a triangle on the graph
complements the asymptotic P-values calculated via the methods
of~\cite{tygert_pvals}.
The absolute deviation $\max_{0 \le j \le m} |C_j|$ expected
under the null hypothesis of perfect calibration is $\sqrt{\pi/2} \approx 1.25$
times the square root of the variance of $C_m$
in the asymptotic limit treated by Section~3.1 of~\cite{tygert_pvals}.
So the height of the triangle characterizes this expectation, too.

\begin{remark}
An alternative to~(\ref{variance}) is the following estimate
of the variance of $C_m$:
\begin{equation}
\label{unbiased}
\frac{\sum_{k=1}^m (\tilde{T}_k-S_k)^2 \cdot (\tilde{W}_k)^2}
     {\left(\sum_{k=1}^m \tilde{W}_k\right)^2},
\end{equation}
which is unbiased for all possible weights
$\tilde{W}_1$, $\tilde{W}_2$, \dots, $\tilde{W}_m$ under the null hypothesis
that $\E[\tilde{T}_k] = S_k$ for $k = 1$, $2$, \dots, $m$.
The estimate~(\ref{unbiased}) is unbiased since the expected value
of~(\ref{unbiased}) is equal to the variance of $C_m$ from~(\ref{cumsum})
(because $\tilde{T}_1$, $\tilde{T}_2$, \dots, $\tilde{T}_m$ are independent).
Linear trends away from perfect calibration cancel
in the estimate~(\ref{variance}) but not in~(\ref{unbiased}),
enhancing the statistical power of~(\ref{variance}) against linear trends
away from perfect calibration.
Still another estimate of the variance of $C_m$, similar to~(\ref{unbiased}),
is
\begin{equation}
\label{unaveraged}
\frac{\sum_{j=1}^m \sum_{k=1}^{n_j} \left(T^{(k)}_j-S_j\right)^2
      \cdot \left(W^{(k)}_j\right)^2}
     {\left(\sum_{j=1}^m \sum_{k=1}^{n_j} W^{(k)}_j\right)^2},
\end{equation}
which omits the averaging for degenerate confidence levels.
The estimate $\sigma^2$ used in the present paper is the minimum
of~(\ref{variance}), (\ref{unbiased}), and~(\ref{unaveraged}).
The minimum takes advantage of the enhanced statistical power
of~(\ref{variance}) against linear trends while inheriting potential bias
when the aggregated weights are non-uniform. When the aggregated weights
are uniform, all three estimators in the minimum are unbiased
under the null hypothesis that $\E\left[T^{(k)}_j\right] = S_j$
for $k = 1$, $2$, \dots, $n_j$ and $j = 1$, $2$, \dots, $m$.
\end{remark}

\begin{remark}
\label{remark}
The methodology of the present subsection is the special case
of~\cite{kloumann-korevaar-mcconnell-tygert-zhao} with the pairing of responses
$\left(T^{(1)}_1, S_1\right)$, $\left(T^{(2)}_1, S_1\right)$, \dots,
$\left(T^{(n_m - 1)}_m, S_m\right)$, $\left(T^{(n_m)}_m, S_m\right)$
together with the corresponding scores $S_1$, $S_2$, \dots, $S_m$
and associated weights
$W^{(1)}_1$, $W^{(2)}_1$, \dots, $W^{(n_m - 1)}_m$, $W^{(n_m)}_m$.
Thus, the second response in each pair $\left(T^{(k)}_j, S_j\right)$
is the same as the corresponding score $S_j$
(which is why this is a special case; generally the second response
in each pair need not be the same as the corresponding score).
\end{remark}

\subsection{Re-weighting when prevalence is low}
\label{low-prevalence}

This subsection shows how to downweight small differences
when the prevalence of substantial differences is low.

In many scenarios, especially when the distribution of ground-truth ratings
is highly skewed, most of the similarities
$T^{(1)}_1$, $T^{(2)}_1$, \dots, $T^{(n_m - 1)}_m$, $T^{(n_m)}_m$
can be expected to be high even if the ratings
$R^{(1)}_1$, $R^{(2)}_1$, \dots, $R^{(n_m - 1)}_m$, $R^{(n_m)}_m$
were assigned randomly according to the distribution of the ratings
$Q^{(1)}_1$, $Q^{(2)}_1$, \dots, $Q^{(n_m - 1)}_m$, $Q^{(n_m)}_m$
(or even when assigned randomly knowing only the skew of the distribution).
In such cases, the high similarities can overwhelm the low similarities;
re-weighting the data may be desirable in such circumstances.

The weighted average prevalence of low similarities is
\begin{equation}
\label{prevalence}
P = \frac{\sum_{j=1}^m \sum_{k=1}^{n_j} \left( 1 - T^{(k)}_j \right)
          \cdot W^{(k)}_j}{\sum_{j=1}^m \sum_{k=1}^{n_j} W^{(k)}_j}
  = \frac{\sum_{j=1}^m (1 - \tilde{T}_j) \cdot \tilde{W}_j}
         {\sum_{j=1}^m \tilde{W}_j}.
\end{equation}
A suitable re-weighting would be to multiply the weight $W^{(k)}_j$
associated with a similarity $T^{(k)}_j$
by $1-T^{(k)}_j + T^{(k)}_j \cdot P$.
When $P$ is closer to 0 than to 1, this re-weighting
will downweight the contribution of high similarities so as not to overwhelm
the contribution of low similarities.

Of course, if instead the prevalence of high similarities is low,
then re-weighting by multiplying the weight $W^{(k)}_j$
by $T^{(k)}_j + \left( 1 - T^{(k)}_j \right) (1 - P)$
will downweight the contribution of low similarities so as not to overwhelm
the contribution of high similarities.
The prevalence of high similarities is low when $P$ is closer to 1 than to 0.

Naturally, all such re-weighting is a heuristic that strictly speaking goes
outside the statistical formulation of the present paper (the present paper
assumes that the weights are deterministic quantities, not random variables).
As such, the Kuiper metrics, the associated asymptotic P-values, the graphs
of cumulative differences, and the triangles at the origin are just descriptive
statistics under the re-weighting. The formal interpretations of statistical
significance proven rigorously without the re-weighting become heuristics under
the re-weighting. Naturally, the meaning of calibration changes
when using re-weighting that depends on the outcomes being assessed
for calibration.

\subsection{Calculating confidence from probability distributions}
\label{softmax}

This subsection estimates confidence from probability distributions
over ratings.
There is no need for the methods of the present subsection
if the estimate of confidence is provided directly;
for instance, a large language model can often report an estimate of confidence
simply by prompting or otherwise querying the model to provide
such an estimate directly.

Yet, in much of modern machine learning,
the final rating reported is the argmax
of a probability distribution over all possible ratings.
For example, neural networks often output the results of a softmax,
which are of course a probability distribution over the possible ratings.
Many methods maximize the likelihood over ratings ranging from 0 to 1,
and the resulting likelihood normally can be normalized
to become a proper probability distribution.

Consider such a probability distribution over all ratings,
say $p_1$, $p_2$, \dots, $p_{\ell}$ if there are $\ell$ possible ratings
$0$, $1/(\ell-1)$, $2/(\ell-1)$, \dots, $(\ell-2)/(\ell-1)$, $1$.
(These $\ell$ possible ratings,
$0$, $1/(\ell-1)$, $2/(\ell-1)$, \dots, $(\ell-2)/(\ell-1)$, $1$,
are known as an $\ell$-point Likert scale.)
Or there can be a probability density function $p(x)$ over $x$
in the unit interval $[0, 1]$.
Suppose that the similarity between ratings $R^{(k)}_j$ and $Q^{(k)}_j$
is given by $T^{(k)}_j = 1 - d\left(R^{(k)}_j, Q^{(k)}_j\right)$,
for $k = 1$, $2$, \dots, $n_j$ and $j = 1$, $2$, \dots, $m$,
where $d$ is a measure of the difference between $R^{(k)}_j$ and $Q^{(k)}_j$,
ranging from 0 to 1, such as a distance function (also known as a ``metric'').
For example, $d$ could be the absolute value
$d\left(R^{(k)}_j, Q^{(k)}_j\right) = \left|R^{(k)}_j - Q^{(k)}_j\right|$
or the square
$d\left(R^{(k)}_j, Q^{(k)}_j\right) = \left|R^{(k)}_j - Q^{(k)}_j\right|^2$,
if $R^{(1)}_1$, $R^{(2)}_1$, \dots, $R^{(n_m - 1)}_m$, $R^{(n_m)}_m$
and $Q^{(1)}_1$, $Q^{(2)}_1$, \dots, $Q^{(n_m - 1)}_m$, $Q^{(n_m)}_m$
are real numbers in the unit interval $[0, 1]$.

The rating $(j-1)/(\ell-1)$ or $x$ predicted by a model is that which maximizes
$p_j$ or $p(x)$. Conventionally, the confidence associated
with the predicted rating is then $p_j$ or $p(x)$.
However, in the setting of the present paper, a more natural estimate
of confidence is the average
\begin{equation}
S = \sum_{i=1}^{\ell}
\left( 1 - d\left(\frac{i-1}{\ell-1}, \frac{j-1}{\ell-1}\right) \right) \, p_i
= 1 - \sum_{i=1}^{\ell} d\left(\frac{i-1}{\ell-1}, \frac{j-1}{\ell-1}\right)
\, p_i
\end{equation}
or
\begin{equation}
\label{integral}
S = \int_0^1 (1 - d(y, x)) \, p(y) \, dy = 1 - \int_0^1 d(y, x) \, p(y) \, dy,
\end{equation}
where again $j$ is an integer from $1$, $2$, \dots, $\ell$
for which $p_j$ is maximal and $x$ is a real number
from the unit interval $[0, 1]$ for which $p(x)$ is maximal.

This estimate ensures that the expected value when drawing the rating $R$
from the model's probability distribution $p_1$, $p_2$, \dots, $p_{\ell}$ is
\begin{equation}
\E[T] = \E\left[1 - d\left(R, \frac{j-1}{\ell-1}\right)\right]
= \sum_{i=1}^{\ell}
\left( 1 - d\left(\frac{i-1}{\ell-1}, \frac{j-1}{\ell-1}\right) \right) \, p_i
= S
\end{equation}
and when drawing the rating from the model's probability distribution $p(y)$
is
\begin{equation}
\E[T] = \E[1 - d(R, x)] = \int_0^1 (1 - d(y, x)) \, p(y) \, dy = S,
\end{equation}
so that the expected miscalibration (\hspace{-2pt}$\E[T] - S$) is zero.

Very often, standard statistical or probabilistic models are most appropriate
when applied only after transforming the ratings by applying to them
a monotonically increasing function. For instance, standard normal noise
could be more natural for the statistical model after mapping the ratings
from a bounded interval of real numbers onto the entire real line;
the logit and probit functions discussed shortly are typical examples
of such transformations effecting the mappings.
After all, the range of values of standard normal noise is unbounded,
whereas the range of ratings is typically bounded.
If the ratings get transformed via the inverse of a function $f$,
then the change of variables for the integral in~(\ref{integral}) yields
\begin{equation}
\label{change-of-variables}
\int_0^1 d(y, x) \, p(y) \, dy
= \int_{f^{-1}(0)}^{f^{-1}(1)} d(f(v), f(u)) \; p(f(v)) \; df(v)
\end{equation}
with
\begin{equation}
x = f(u)
\end{equation}
and
\begin{equation}
y = f(v).
\end{equation}
Similarly, the maximum likelihood used for estimating confidence would be
$p(f(u)) \; df(u)/du$ when transforming via $f^{-1}$.
For example, if $f$ is the standard logistic function
\begin{equation}
f(u) = \frac{1}{1 + \exp(-u)},
\end{equation}
then
\begin{equation}
df(v) = f(v) \, (1 - f(v)) \, dv
\end{equation}
and $f^{-1}$ is the logit function
\begin{equation}
f^{-1}(x) = \ln\left( \frac{x}{1-x} \right)
\end{equation}
with
\begin{equation}
f^{-1}(0) = -\infty
\end{equation}
and
\begin{equation}
f^{-1}(1) = \infty.
\end{equation}
Similarly, if $f$ is a standard normal variate's
cumulative distribution function
\begin{equation}
f(u) = \frac{1}{\sqrt{2 \pi}} \int_{-\infty}^u \exp(-v^2 / 2) \, dv,
\end{equation}
then
\begin{equation}
\label{normaldist}
df(v) = \frac{\exp(-v^2 / 2)}{\sqrt{2 \pi}} \, dv
\end{equation}
and $f^{-1}$ is the probit function (the quantile function
for the standard normal distribution) with
\begin{equation}
f^{-1}(0) = -\infty
\end{equation}
and
\begin{equation}
f^{-1}(1) = \infty.
\end{equation}
If we use continuous multi-linear least-squares regression
in the transformed domain for which the variables become normally distributed,
then this latter case holds and
\begin{equation}
\label{offset}
p(f(v)) \, df(v) = \frac{1}{\sqrt{2 \pi \var(u)}}
\; \exp\left(-\frac{(u-v)^2}{2 \var(u)}\right) \, dv,
\end{equation}
where $\var(u)$ is the predictive variance, namely, the square
of the standard deviation of an estimate $v$ around $u$
(with the estimate being an individual prediction).
Combining~(\ref{change-of-variables}) and~(\ref{offset}) yields
\begin{equation}
\label{reweighted}
\int_0^1 d(y, x) \, p(y) \, dy
= \frac{1}{\sqrt{2 \pi \var(u)}} \int_{-\infty}^{\infty} d(f(v), f(u))
\, \exp\left(-\frac{(u-v)^2}{2 \var(u)}\right) \, dv,
\end{equation}
where again $f$ is the cumulative distribution function
of a standard normal variate and $\var(u)$ is the predictive variance
(the square of the standard deviation of an estimate $v$ around $u$,
with the estimate being an individual prediction).

\subsection{Post-hoc calibration}
\label{post-hoc}

This subsection discusses possibilities for calibration of predictions
from particular machine-learned models.

We omit consideration of calibration via logistic regression
or temperature scaling for our models based on logistic regression
or (multi-)linear least-squares regression, for the following reasons.
Calibrating logistic regression with further logistic regression
or temperature scaling does nearly nothing (and if the calibration set
is the same as the training set, it actually does nothing).
Neither logistic regression nor temperature scaling
applies directly to (multi-)linear least-squares regression,
as the latter involves responses that may take on a continuum of values.

The confidences constructed in the previous subsection,
Subsection~\ref{softmax}, are based on likelihoods that may not come
from properly or appropriately normalized probability distributions.
The appropriate scale factor by which to multiply all the confidences
is unclear a priori.
However, the scale factor can be chosen such that the sum of the confidences
is equal to the sum of the responses on the training set.
This choice of scale factor may result in some confidences being higher than 1
on the test set; those should get clipped back down to 1.

\section{Results}
\label{results}

This section illustrates on several data sets
the methods of the preceding section. Subsection~\ref{uci} considers data sets
from the Machine Learning Repository of the University of California, Irvine.
Subsection~\ref{helpsteer2} considers data from HelpSteer2
of~\cite{wang-dong-delalleau-zeng-shen-egert-zhang-sreedhar-kuchaiev},
suitable for evaluating a large language model.
Our implementations leverage Remark~\ref{remark}
from Subsection~\ref{cumstats}, simply recycling the Python packages
of~\cite{kloumann-korevaar-mcconnell-tygert-zhao} and~\cite{tygert_biostats}
(for cumulative graphs and Kuiper metrics)
and~\cite{tygert_pvals} (for the asymptotic P-values
associated with the Kuiper metrics).\footnote{An open-source software package
that can reproduce all results reported in the present paper is available at
\url{https://github.com/facebookresearch/nonbin}}

\subsection{Data from the Machine Learning Repository of U.C.\ Irvine}
\label{uci}

This subsection considers four data sets from the Machine Learning Repository
of U.C.\ Irvine, namely ``Car Evaluation,'' ``Wine Quality,''
``Energy Efficiency,'' and ``Travel Review Ratings.''

``Car Evaluation'' is a classic synthetic data set,
generated from a decision tree; the data set is available
at~\url{https://archive.ics.uci.edu/dataset/19/car+evaluation}
under the CC BY 4.0 copyright license.
Detailed description of the synthesis of the data set
is available from~\cite{bohanec-rajkovic}.
In brief, the data set consists of 1,728 examples,
each rating the condition of a car as ``unacceptable,'' ``acceptable,''
``good,'' or ``very good.'' We categorize these numerically as 0, 1, 2, and 3,
respectively. There are also six features per example:
the purchase price, the cost of maintenance, the number of doors,
the number of passengers, the size of the trunk, and the level
of safety features.
All features are on Likert scales of varying sizes (3-point or 4-point).

``Wine Quality'' is an anonymized, de-identified data set;
the data set is available for download
at~\url{https://archive.ics.uci.edu/dataset/186/wine+quality}
under the CC BY 4.0 copyright license.
Detailed description of the study, including construction of the data set
and preservation of the privacy of the participants in the study,
is available from~\cite{cortez-cerdeira-almeida-matos-reis}.
To summarize, the data set consists of examples of red and white wines;
however, we consider only the white wines, of which there are 4,898.
Each example comes with a rating of quality on a 7-point Likert scale.
There are eleven features per example:
density, pH, fixed acidity, volatile acidity, concentration of citric acid,
concentration of residual sugar, concentration of chlorides,
concentration of free sulfur dioxide, total concentration of sulfur dioxide,
concentration of sulfates, and concentration of alcohol.
All features take on continuous, real values.

``Energy Efficiency'' is a classic synthetic data set,
generated via a physical simulation; the data set is available
at~\url{https://archive.ics.uci.edu/dataset/242/energy+efficiency}
under the CC BY 4.0 copyright license.
Detailed description of the synthesis of the data set
is available from~\cite{tsanas-xifara}.
Briefly, the data set consists of 768 examples,
each giving the energy rating (the heating load) of a building;
the rating can take a continuum of real values.
There are eight features per example:
compactness, surface area, wall area, roof area, height, orientation,
glazing (glass) area, and glazing (glass) area distribution.
Each feature is integer- or real-valued.

``Travel Review Ratings'' is an anonymized data set,
with the raters de-identified to scrub away the attribution
that the raters had made available publicly on the World Wide Web;
the data set is available
at~\url{https://archive.ics.uci.edu/dataset/485/travel+review+ratings}
under the CC BY 4.0 copyright license.
Description of the construction of the data set
is available from~\cite{renjith-sreekumar-jathavedan}.
In brief, the data set consists of 5,456 examples,
each giving the average rating across a selection of restaurants,
with the resulting average being on a continuum of real values
(which we normalize to the unit interval $[0, 1]$).
The data set (omitting three features mentioned shortly)
also includes another twenty features per example,
each giving the same user's average rating for travel destinations
other than restaurants (for our processing, we drop the ratings
of local services and of gardens, since omitting those features
improves the machine-learned predictions;
we also drop ratings of burger or pizza shops,
since those are ``restaurants'' \dots\ including them for predicting ratings
of restaurants could be cheating).
All features could take on a continuum of real values.

We reserve a quarter of the examples in the data set for the test set
and use the rest for training.
The ratings $Q_1^{(1)}$, $Q_1^{(2)}$, \dots, $Q_m^{(n_m - 1)}$, $Q_m^{(n_m)}$
are the ``ground-truth'' ratings from the data set.
The ratings $R_1^{(1)}$, $R_1^{(2)}$, \dots, $R_m^{(n_m - 1)}$, $R_m^{(n_m)}$
are predictions from a machine-learned model detailed shortly.
Similarly, the corresponding confidence levels $S_1$, $S_2$, \dots, $S_m$
come from the likelihoods assigned to the predictions
by the machine-learned statistical model.

In Tables~\ref{absval}--\ref{errors},
``Cars'' refers to the ``Car Evaluation'' data,
``Wines'' refers to the ``Wine Quality'' data,
``Energy'' refers to the ``Energy Efficiency'' data,
and ``Travel'' refers to the ``Travel Review Ratings'' data.
All our data processing leverages the software package, {\tt statsmodels},
of~\cite{seabold-perktold}.
``Logistic'' refers to (multinomial) logistic regression
(``MNLogit'' in {\tt statsmodels}),
``Ordinal'' refers to ordinal regression
(``OrderedModel'' in {\tt statsmodels}),
and ``OLS'' refers to (multi-)linear least-squares regression,
also known as ``ordinary least squares'' or the ``general linear model''
(``OLS'' in {\tt statsmodels}).

When fitting OLS, we first re-scale the possible range of the rating
to the interval $[0.05, 0.95]$ and apply to the re-scaled rating the inverse
of the cumulative distribution function for the standard normal distribution
(which is also known as the quantile function
for the standard normal distribution).
We also apply the cumulative distribution function
for the standard normal distribution to the obtained predictions from OLS,
in order to reverse the previous application of the inverse
of the cumulative distribution function.
Thus, with OLS we apply the same transformations as with probit regression,
but without restricting the targeted ratings to be only 0 or 1
as in probit regression.
(Re-scaling the initial rating to the interval $[0.05, 0.95]$
rather than to the unit interval $[0, 1]$ regularizes the predictions a bit,
reducing the root-mean-square errors somewhat.)
Note that~(\ref{reweighted}) pertains to this application of OLS
with transformations via the cumulative distribution function
of the standard normal distribution.

``Averaged Confidence'' refers to whether the estimate of confidence
involves a weighted average across the full range of possible ratings
or, on the contrary, is only the likelihood of the rating
with the maximum likelihood; for OLS, the maximum likelihood is that
in the domain transformed by the inverse of the cumulative distribution
function of the standard normal distribution, given by~(\ref{offset}).
Subsection~\ref{softmax} above further details the meaning
of ``Averaged Confidence.''
[The maximum likelihood for the likelihood density function of OLS can exceed 1;
the estimate of confidence for such a maximum likelihood has to be clipped down
to 1 in such a case.
Clipping to 1 is necessary for all maximum-likelihood estimates on the test set
for the data set, ``Energy.''
These estimates --- all being the same constant across the test set
following fitting on the training set --- then trivially attain
nearly perfect calibration after the re-scaling discussed shortly.
For these cases, the Kuiper metric is simply the absolute value
of the weighted average difference of the similarities from the estimate
of confidence; the Kolmogorov-Smirnov metric can be considered to be the same.
Courtesy of the central limit theorem, a natural asymptotic P-value
is one minus the cumulative distribution function of the absolute value
of a standard normal variate, evaluating the cumulative distribution function
at the value of the metric divided by the weighted standard error
of the weighted average of similarities. This P-value is of course equal
to two minus twice the cumulative distribution function
of a standard normal variate, evaluating the cumulative distribution function
at the same value of the metric divided by the weighted standard error.]
``Re-scaled Confidence'' refers to whether the estimate of confidence
gets normalized such that the average confidence
is equal to the average response on the training set
(this amounts to adjusting the normalization of the likelihood;
likelihood need not be a properly normalized probability distribution).
Subsection~\ref{post-hoc} above further details the meaning
of ``Re-scaled Confidence.''

Tables~\ref{absval}, \ref{absval_reweighted}, \ref{square},
and~\ref{square_reweighted} report the Kuiper metrics
of~(\ref{kuiper0}) and~(\ref{kuiper1}) on the test set.
Tables~\ref{absval_P}, \ref{absval_P_reweighted}, \ref{square_P},
and~\ref{square_P_reweighted} report the corresponding asymptotic P-values.
The raw metrics themselves directly measure effect size
on a universally normalized scale from 0 to 1,
while the P-values indicate statistical significance.
Tables~\ref{absval_reweighted}, \ref{absval_P_reweighted},
\ref{square_reweighted}, and~\ref{square_P_reweighted}
include the re-weighting of Subsection~\ref{low-prevalence},
suitable for when the prevalence of low similarities is low.
Tables~\ref{prevalence_absval} and~\ref{prevalence_square}
report the corresponding prevalences of low similarities
(that is, of large differences in ratings).

Table~\ref{errors} reports the root-mean-square errors
and exact top-1 accuracies on the test set, for reference.
The root-mean-square errors are likely much more meaningful
than the exact top-1 accuracies, as there is no particular reason
that a model should be able to predict the exact right rating
rather than a rating that is merely close to the exact right rating.
The root-mean-square is for ratings first normalized to range from 0 to 1
on the test set.

In Tables~\ref{absval}, \ref{absval_reweighted}, \ref{square},
and~\ref{square_reweighted}, the Kuiper metrics generally do not decrease
significantly when moving from averaged to maximum confidence estimates,
indicating that the weighted averaging of Subsection~\ref{softmax} improves
the estimates of confidence (``Cars,'' ``Energy,'' and ``Travel'' display
some exceptions). Substantial exceptions to these general tendencies
not to decrease significantly occur when the estimated confidences
without averaging include large clusters of the same values.
Such degeneration of estimates, with many estimates taking the same value,
indicates that the estimates might be suboptimal or lack nuance
to resolve finer granularity. Such degeneracies can reduce the Kuiper metrics
despite being undesirable.

The Kuiper metrics also generally increase when moving
from re-scaled to un-scaled confidence estimates
in Tables~\ref{absval_reweighted} and~\ref{square_reweighted},
indicating that the likelihood normalization of Subsection~\ref{post-hoc}
improves the estimates of confidence under the re-weighting
of Subsection~\ref{low-prevalence}, too.
Overall, confidence estimates that are about the best among those considered
use both the method of Subsection~\ref{softmax} and the method
of Subsection~\ref{post-hoc} --- both \{1\} averaging contributions
(suitably weighted) to the confidence across the full range of possible ratings
on a Likert scale or scale from 0 to 1 and \{2\} normalizing the likelihoods
feeding into the estimates of confidence such that the average confidence
is equal to the average response on the training set.
Omitting the normalization of \{2\} can be reasonable when averaging
as in Subsection~\ref{softmax} while not re-weighting for low prevalence
as in Subsection~\ref{low-prevalence};
however, the normalization is usually beneficial in the other cases
and seldom too harmful even in this particular case.


\begin{table}
\begin{center}
\begin{tabular}{cccccccc}
Averaged & Re-scaled & Cars & Cars & Wines & Wines & Energy & Travel \\
Confidence? & Confidence? & (Logistic) & (Ordinal) & (Logistic) & (Ordinal) & (OLS) & (OLS) \\\hline
yes & yes & 0.0101 & 0.0081 & 0.0051 & 0.0048 & 0.0052 & 0.0157 \\
no & yes & 0.0564 & 0.0616 & 0.0401 & 0.0320 & 0.0023 & 0.0075 \\
yes & no & 0.0062 & 0.0080 & 0.0039 & 0.0048 & 0.0074 & 0.0135 \\
no & no & 0.1109 & 0.1198 & 0.3737 & 0.3850 & 0.0594 & 0.1934
\end{tabular}
\caption{Kuiper metrics for the distance function $d(R, Q) = |R - Q|$}
\label{absval}
\end{center}
\end{table}

\begin{table}
\begin{center}
\begin{tabular}{cccccccc}
Averaged & Re-scaled & Cars & Cars & Wines & Wines & Energy & Travel \\
Confidence? & Confidence? & (Logistic) & (Ordinal) & (Logistic) & (Ordinal) & (OLS) & (OLS) \\\hline
yes & yes & 0.0523 & 0.0343 & 0.0066 & 0.0065 & 0.0065 & 0.0098 \\
no & yes & 0.0502 & 0.0311 & 0.0343 & 0.0302 & 0.0053 & 0.0130 \\
yes & no & 0.1259 & 0.1167 & 0.0591 & 0.0580 & 0.0223 & 0.0447 \\
no & no & 0.0514 & 0.0547 & 0.3211 & 0.3319 & 0.0801 & 0.1483
\end{tabular}
\caption{Kuiper metrics for the distance function $d(R, Q) = |R - Q|$ with the re-weighting of Subsection~\ref{low-prevalence} for low prevalence of low similarities}
\label{absval_reweighted}
\end{center}
\end{table}

\begin{table}
\begin{center}
\begin{tabular}{cccccccc}
Averaged & Re-scaled & Cars & Cars & Wines & Wines & Energy & Travel \\
Confidence? & Confidence? & (Logistic) & (Ordinal) & (Logistic) & (Ordinal) & (OLS) & (OLS) \\\hline
yes & yes & 0.3462 & 0.7020 & 0.3398 & 0.4100 & 0.4055 & 0.0000 \\
no & yes & 0.0000 & 0.0000 & 0.0000 & 0.0000 & 0.5278 & 0.0775 \\
yes & no & 0.9136 & 0.7186 & 0.6667 & 0.4039 & 0.0842 & 0.0001 \\
no & no & 0.0000 & 0.0000 & 0.0000 & 0.0000 & 0.0000 & 0.0000
\end{tabular}
\caption{Kuiper P-values for the distance function $d(R, Q) = |R - Q|$}
\label{absval_P}
\end{center}
\end{table}

\begin{table}
\begin{center}
\begin{tabular}{cccccccc}
Averaged & Re-scaled & Cars & Cars & Wines & Wines & Energy & Travel \\
Confidence? & Confidence? & (Logistic) & (Ordinal) & (Logistic) & (Ordinal) & (OLS) & (OLS) \\\hline
yes & yes & 0.0009 & 0.0613 & 0.4460 & 0.4416 & 0.4486 & 0.0698 \\
no & yes & 0.0020 & 0.0393 & 0.0000 & 0.0000 & 0.2957 & 0.0086 \\
yes & no & 0.0000 & 0.0000 & 0.0000 & 0.0000 & 0.0000 & 0.0000 \\
no & no & 0.0014 & 0.0000 & 0.0000 & 0.0000 & 0.0000 & 0.0000
\end{tabular}
\caption{Kuiper P-values for the distance function $d(R, Q) = |R - Q|$ with the re-weighting of Subsection~\ref{low-prevalence} for low prevalence of low similarities}
\label{absval_P_reweighted}
\end{center}
\end{table}

\begin{table}
\begin{center}
\begin{tabular}{cccccc}
Cars & Cars & Wines & Wines & Energy & Travel \\
(Logistic) & (Ordinal) & (Logistic) & (Ordinal) & (OLS) & (OLS) \\\hline
0.0610 & 0.0687 & 0.0888 & 0.0901 & 0.0594 & 0.1466
\end{tabular}
\caption{Prevalence from~(\ref{prevalence}) of low similarities (that is to say, large differences) on the test set, with the distance function $d(R, Q) = |R - Q|$}
\label{prevalence_absval}
\end{center}
\end{table}

\begin{table}
\begin{center}
\begin{tabular}{cccccccc}
Averaged & Re-scaled & Cars & Cars & Wines & Wines & Energy & Travel \\
Confidence? & Confidence? & (Logistic) & (Ordinal) & (Logistic) & (Ordinal) & (OLS) & (OLS) \\\hline
yes & yes & 0.0074 & 0.0039 & 0.0016 & 0.0015 & 0.0010 & 0.0038 \\
no & yes & 0.0769 & 0.0828 & 0.0488 & 0.0384 & 0.0008 & 0.0043 \\
yes & no & 0.0030 & 0.0056 & 0.0013 & 0.0017 & 0.0013 & 0.0033 \\
no & no & 0.1474 & 0.1604 & 0.4438 & 0.4564 & 0.0061 & 0.3041
\end{tabular}
\caption{Kuiper metrics for the divergence function $d(R, Q) = |R - Q|^2$}
\label{square}
\end{center}
\end{table}

\begin{table}
\begin{center}
\begin{tabular}{cccccccc}
Averaged & Re-scaled & Cars & Cars & Wines & Wines & Energy & Travel \\
Confidence? & Confidence? & (Logistic) & (Ordinal) & (Logistic) & (Ordinal) & (OLS) & (OLS) \\\hline
yes & yes & 0.0789 & 0.0374 & 0.0076 & 0.0050 & 0.0022 & 0.0110 \\
no & yes & 0.0943 & 0.0664 & 0.0417 & 0.0365 & 0.0017 & 0.0146 \\
yes & no & 0.0765 & 0.0708 & 0.0276 & 0.0272 & 0.0076 & 0.0503 \\
no & no & 0.1489 & 0.1711 & 0.4245 & 0.4341 & 0.0133 & 0.2543
\end{tabular}
\caption{Kuiper metrics for the divergence function $d(R, Q) = |R - Q|^2$ with the re-weighting of Subsection~\ref{low-prevalence} for low prevalence of low similarities}
\label{square_reweighted}
\end{center}
\end{table}

\begin{table}
\begin{center}
\begin{tabular}{cccccccc}
Averaged & Re-scaled & Cars & Cars & Wines & Wines & Energy & Travel \\
Confidence? & Confidence? & (Logistic) & (Ordinal) & (Logistic) & (Ordinal) & (OLS) & (OLS) \\\hline
yes & yes & 0.0467 & 0.7151 & 0.3143 & 0.4060 & 0.4789 & 0.0688 \\
no & yes & 0.0000 & 0.0000 & 0.0000 & 0.0000 & 0.2620 & 0.0337 \\
yes & no & 0.9158 & 0.2618 & 0.5366 & 0.2045 & 0.1162 & 0.1730 \\
no & no & 0.0000 & 0.0000 & 0.0000 & 0.0000 & 0.0000 & 0.0000
\end{tabular}
\caption{Kuiper P-values for the divergence function $d(R, Q) = |R - Q|^2$}
\label{square_P}
\end{center}
\end{table}

\begin{table}
\begin{center}
\begin{tabular}{cccccccc}
Averaged & Re-scaled & Cars & Cars & Wines & Wines & Energy & Travel \\
Confidence? & Confidence? & (Logistic) & (Ordinal) & (Logistic) & (Ordinal) & (OLS) & (OLS) \\\hline
yes & yes & 0.0000 & 0.0134 & 0.1338 & 0.6040 & 0.2776 & 0.0294 \\
no & yes & 0.0000 & 0.0000 & 0.0000 & 0.0000 & 0.2744 & 0.0016 \\
yes & no & 0.0000 & 0.0000 & 0.0000 & 0.0000 & 0.0000 & 0.0000 \\
no & no & 0.0000 & 0.0000 & 0.0000 & 0.0000 & 0.0000 & 0.0000
\end{tabular}
\caption{Kuiper P-values for the divergence function $d(R, Q) = |R - Q|^2$ with the re-weighting of Subsection~\ref{low-prevalence} for low prevalence of low similarities}
\label{square_P_reweighted}
\end{center}
\end{table}

\begin{table}
\begin{center}
\begin{tabular}{cccccc}
Cars & Cars & Wines & Wines & Energy & Travel \\
(Logistic) & (Ordinal) & (Logistic) & (Ordinal) & (OLS) & (OLS) \\\hline
0.0244 & 0.0280 & 0.0187 & 0.0187 & 0.0061 & 0.0358
\end{tabular}
\caption{Prevalence from~(\ref{prevalence}) of low similarities (that is to say, large differences) on the test set, with the divergence function $d(R, Q) = |R - Q|^2$}
\label{prevalence_square}
\end{center}
\end{table}

\begin{table}
\begin{center}
\begin{tabular}{ccccccc}
& Cars & Cars & Wines & Wines & Energy & Travel \\
Metric & (Logistic) & (Ordinal) & (Logistic) & (Ordinal) & (OLS) & (OLS) \\\hline
root-mean-square error & 0.1563 & 0.1674 & 0.1367 & 0.1369 & 0.0789 & 0.1893 \\
exact top-1 accuracy & 0.8356 & 0.8171 & 0.5302 & 0.5188
\end{tabular}
\caption{Accuracies and errors on the test set (accuracy views nearby ratings as completely different; root-mean-square error is more meaningful)}
\label{errors}
\end{center}
\end{table}


\subsection{Data from HelpSteer2}
\label{helpsteer2}

This subsection considers data from HelpSteer2
of~\cite{wang-dong-delalleau-zeng-shen-egert-zhang-sreedhar-kuchaiev}.

HelpSteer2 is a data set with 20,324 examples in its split for training
and 1,038 examples in its validation split for testing
(we use only the latter --- those meant for testing --- in our experiments).
Each example includes a prompt, a text response, and ratings
along five dimensions.
The ratings come from human assessments of five attributes,
namely ``helpfulness/understanding,'' ``correctness/completeness,''
``coherence/clarity,'' ``simple vs.\ complex language,''
and ``succinct vs.\ verbose language.''
For HelpSteer2, all attributes are considered positive properties
or at least attain higher ratings when aligned with the given concept.
The ratings are on a five-point Likert scale,
with each rating being an integer (0, 1, 2, 3, or 4).
The data is available
at~\url{https://huggingface.co/datasets/nvidia/HelpSteer2}
under the CC BY 4.0 copyright license.

The ratings $Q_1^{(1)}$, $Q_1^{(2)}$, \dots, $Q_m^{(n_m - 1)}$, $Q_m^{(n_m)}$
are the ``ground-truth'' ratings from the data set.
The ratings $R_1^{(1)}$, $R_1^{(2)}$, \dots, $R_m^{(n_m - 1)}$, $R_m^{(n_m)}$
are predictions from a large language model (LLM) detailed shortly.
The corresponding confidence levels $S_1$, $S_2$, \dots, $S_m$
come from querying the LLM directly to estimate its confidence,
via the prompt detailed in Appendix~\ref{promptapp}.

All experiments reported in the present subsection
are on the examples from the validation set (those meant for testing).
And all experiments retry each individual example until the LLM correctly
follows the instructions in the prompt, generating output
from which the rating and estimated level of confidence can be extracted
via simple parsing with regular expressions.
The retries leverage the Python package {\tt tenacity}
detailed in the section, ``Retrying with tenacity,''
of the chapter, ``Designing for failure,'' of~\cite{danjou}.
The experiments run asynchronously with an API compatible with OpenAI's
(as provided in the Python package, {\tt openai}).
This set-up yields slightly different results upon successive runs,
due to the random sampling in the LLM.
However, the results remain very similar over multiple runs,
at least in all experiments reported in the present paper.
Appendix~\ref{graphs} displays the graphs of cumulative differences
from Subsection~\ref{cumstats} together with the Kuiper metrics
and associated approximate P-values, too, complementing
the purely numerical results reported in the present subsection.
Appendix~\ref{additional} plots the mean confidence
and the distribution of confidences,
both plotted against the corresponding rating.
Appendix~\ref{promptapp} presents the prompt used to query the LLM.

Tables~\ref{53206620}--\ref{25823032} report results from several LLMs, namely:
\begin{itemize}
\item Claude 5.5 Haiku --- version 5.5 of Anthropic's most efficient line
of models
\item Claude 4.6 Sonnet --- version 4.6 of Anthropic's workhorse line of models
\item Gemini 3.8 Flash --- version 3.8 of Google's efficient line of models
\item GPT 6.0 Luna --- version 6.0 of OpenAI's most efficient line of models
\item Gemma 4 31B --- version 4 of Google's open-source line of models,
with 31 billion parameters
\item GPT OSS 120B --- OpenAI's open-source model,
with around 120 billion parameters
\end{itemize}
Note that the model architectures and learned parameters of the last two
are available publicly, which is the meaning of an ``open-source'' model
in these cases.

Table~\ref{53206620} reports the Kuiper metrics
of~(\ref{kuiper0}) and~(\ref{kuiper1}) for several LLMs,
with each considering the full validation set pooled over all five criteria
(``helpfulness/understanding,'' ``correctness/completeness,''
``coherence/clarity,'' ``simple vs.\ complex language,''
and ``succinct vs.\ verbose language'').
The first column of Table~\ref{53206620} specifies
the distance or divergence function $d$ to be either the absolute value
$d(R, Q) = |R - Q|$ or the square $d(R, Q) = |R - Q|^2$,
where $R$ and $Q$ are two ratings
(normalized by dividing by the maximum possible rating, 4).
The second column of Table~\ref{53206620} indicates whether we informed
the LLM in our prompt to the LLM about which choice for $d$ we would be using
to assess the calibration of the LLM's estimated levels of confidence
(the very definition of ``confidence'' in the setting of non-binary ratings
does depend on the choice of $d$).
To be precise, the second column of Table~\ref{53206620} specifies
whether the prompt uses exactly the prefix detailed in Appendix~\ref{promptapp}
or instead the prefix omitting several sections,
``Confidence and calibration'' through ``Output instructions.''
Including those sections in the prefix generally improves calibration
for all LLMs with the exception of Anthropic's Claude (whereas including
those sections sometimes harms calibration for Anthropic's Claude,
especially when the divergence function is the absolute value).
Table~\ref{49771373} reports the Kuiper metrics for the same several LLMs
as for all Tables~\ref{53206620}--\ref{25823032},
but now without pooling over the five criteria
(instead conducting the evaluation separately for each criterion).
Table~\ref{49771373} takes the distance function $d$ to be the absolute value
$d(R, Q) = |R - Q|$, where $R$ and $Q$ are two ratings
(normalized by dividing by the maximum possible rating, 4).
Table~\ref{49771373} uses the full prefix detailed
in Appendix~\ref{promptapp}.

Table~\ref{93827157} reports the Kuiper metrics for the same LLMs
as for all Tables~\ref{53206620}--\ref{25823032},
but now with various weightings of the samples.
Table~\ref{93827157} uses the full prefix detailed
in Appendix~\ref{promptapp},
with the distance function $d$ being the absolute value
$d(R, Q) = |R - Q|$, where $R$ and $Q$ are two ratings
(normalized by dividing by the maximum possible rating, 4).
In Table~\ref{93827157}, the weightings have the following meanings:
\begin{itemize}
\item ``uniform'' refers to weights which are all equal
to each other (which is equivalent to omitting any weighting),
\item ``linear'' refers in the notation of Subsection~\ref{notation}
to the weight $W_j^{(k)} = S_j$
for $k = 1$, $2$, \dots, $n_j$ and $j = 1$, $2$, \dots, $m$,
\item ``upweight large diffs.''\ refers to the re-weighting
of Subsection~\ref{low-prevalence}, that is,
$W_j^{(k)} = 1-T^{(k)}_j + T^{(k)}_j \cdot P$
for $k = 1$, $2$, \dots, $n_j$ and $j = 1$, $2$, \dots, $m$,
where $P$ is the prevalence of low similarities defined in~(\ref{prevalence})
and is given numerically in Table~\ref{90443598},
\item ``upweight small diffs.''\ refers to the re-weighting
proposed as an alternative at the end of Subsection~\ref{low-prevalence},
that is, $W_j^{(k)} = T^{(k)}_j + \left(1 - T^{(k)}_j\right) (1-P)$
for $k = 1$, $2$, \dots, $n_j$ and $j = 1$, $2$, \dots, $m$,
where as for ``upweight large diffs.''\ $P$ is the prevalence
of low similarities defined in~(\ref{prevalence})
and is given numerically in Table~\ref{90443598},
\item ``hinge at 0.9'' refers to discarding examples
for which $S_j$ is at most 0.9 and otherwise setting the weight
$W_j^{(k)} = (S_j - 0.9) / (1 - 0.9)$
for $k = 1$, $2$, \dots, $n_j$ and $j = 1$, $2$, \dots, $m$, and
\item ``hinge at 0.94'' refers to discarding examples
for which $S_j$ is at most 0.94 and otherwise setting the weight
$W_j^{(k)} = (S_j - 0.94) / (1 - 0.94)$
for $k = 1$, $2$, \dots, $n_j$ and $j = 1$, $2$, \dots, $m$
(placing the hinge at 0.9 or 0.94 allows for retaining the popular confidences
of 0.95).
\end{itemize}
Table~\ref{90443598}
reports the corresponding prevalence of low similarities
(that is, of large differences in ratings)
for the validation set of HelpSteer2.

Table~\ref{93827157} indicates that uniform and linear weightings
yield similar results. In contrast, the more drastic hinge weightings
do impact the results substantially.
The hinge weightings discard many examples, retaining only a few
with strictly positive weights for some LLMs.
Upweighting large differences between ratings according to the prevalence
of large differences also significantly affects the values
of the Kuiper metrics.
As the prevalence of large differences is relatively low in all examples
reported here (see Table~\ref{90443598}),
upweighting large differences probably makes more sense
than upweighting small differences.

Table~\ref{25823032} reports the root-mean-square errors
and exact top-1 accuracies on the validation set, for reference.
As in the previous subsection,
the root-mean-square errors are likely much more meaningful
than the exact top-1 accuracies, as there is no particular reason
that a model should be able to predict the exact right rating
rather than a rating that is merely close to the exact right rating.
The root-mean-square is for ratings first normalized to range from 0 to 1
rather than the original range of from 0 to 4.

\begin{remark}
If there were any examples in the data set that the LLM were unable to rate
and estimate its confidence in the ratings,
then we could calculate worst-case error bars on the possible values
of the Kuiper metric even though the precise value would be unknown.
Indeed, if the Kuiper metric for the data set when omitting the examples
which the LLM cannot annotate is $H$,
the sum of the weights for the omitted examples is $V$,
and the sum of the weights for the included examples is $W$,
then the true value of the Kuiper metric for the full data set is at least
$(HW-V)/(W+V)$ and is at most $(HW+V)/(W+V)$.
Of course, the true value of the Kuiper metric is also at least 0,
which yields a tighter lower bound if $HW < V$.
\end{remark}


\begin{table}
\centering
\begin{tabular}{cccccccc}
$d(R,Q)$ & \parbox[b]{42pt}{\centering Prompt specifies $d(R,Q)$?} & \parbox[b]{39pt}{\centering Claude 5.5 Haiku} & \parbox[b]{39pt}{\centering Claude 4.6 Sonnet} & \parbox[b]{39pt}{\centering Gemini 3.8 Flash} & \parbox[b]{39pt}{\centering GPT 6.0 Luna} & \parbox[b]{39pt}{\centering Gemma \phantom{444}4\phantom{444} 31B} & \parbox[b]{39pt}{\centering GPT OSS 120B} \\\hline
$|R - Q|\phantom{^2}$ & yes & 0.1315 & 0.0781 & 0.0281 & 0.0155 & 0.0712 & 0.0567 \\
$|R - Q|\phantom{^2}$ & no & 0.1247 & 0.0377 & 0.0607 & 0.1210 & 0.1581 & 0.0498 \\
$|R - Q|^2$ & yes & 0.0848 & 0.1410 & 0.0089 & 0.0177 & 0.0357 & 0.0254 \\
$|R - Q|^2$ & no & 0.2487 & 0.1479 & 0.0466 & 0.0215 & 0.0538 & 0.0586 \\
\end{tabular}
\caption{Kuiper metrics on the validation set of HelpSteer2 (merging the data sets for all five attributes --- helpfulness, correctness, coherence, complexity, and verbosity)}
\label{53206620}
\end{table}

\begin{table}
\vspace{.15in}
\centering
\begin{tabular}{ccccccc}
Attribute & \parbox[b]{39pt}{\centering Claude 5.5 Haiku} & \parbox[b]{39pt}{\centering Claude 4.6 Sonnet} & \parbox[b]{39pt}{\centering Gemini 3.8 Flash} & \parbox[b]{39pt}{\centering GPT 6.0 Luna} & \parbox[b]{39pt}{\centering Gemma \phantom{444}4\phantom{444} 31B} & \parbox[b]{39pt}{\centering GPT OSS 120B} \\\hline
helpful & 0.1158 & 0.0455 & 0.0341 & 0.0558 & 0.0993 & 0.0371 \\
correct & 0.0713 & 0.0335 & 0.0452 & 0.0750 & 0.1371 & 0.0393 \\
coherent & 0.1420 & 0.0867 & 0.0648 & 0.0181 & 0.0255 & 0.0880 \\
complex & 0.1550 & 0.1470 & 0.0585 & 0.0514 & 0.0600 & 0.1262 \\
verbose & 0.1744 & 0.1022 & 0.0448 & 0.0202 & 0.0370 & 0.0948 \\
\end{tabular}
\caption{Kuiper metrics on the validation set of HelpSteer2, with the distance function $d(R, Q) = |R - Q|$}
\label{49771373}
\end{table}

\begin{table}
\centering
\begin{tabular}{ccccccc}
Weighting & \parbox[b]{39pt}{\centering Claude 5.5 Haiku} & \parbox[b]{39pt}{\centering Claude 4.6 Sonnet} & \parbox[b]{39pt}{\centering Gemini 3.8 Flash} & \parbox[b]{39pt}{\centering GPT 6.0 Luna} & \parbox[b]{39pt}{\centering Gemma \phantom{444}4\phantom{444} 31B} & \parbox[b]{39pt}{\centering GPT OSS 120B} \\\hline
uniform & 0.1315 & 0.0781 & 0.0281 & 0.0155 & 0.0712 & 0.0567 \\
linear & 0.1300 & 0.0769 & 0.0289 & 0.0154 & 0.0722 & 0.0509 \\
upweight large diffs. & 0.0653 & 0.0114 & 0.0813 & 0.0896 & 0.1762 & 0.0642 \\
upweight small diffs. & 0.1382 & 0.0847 & 0.0306 & 0.0096 & 0.0621 & 0.0630 \\
hinge at 0.9 & 0.0476 & 0.0161 & 0.0385 & 0.0126 & 0.1086 & 0.0894 \\
hinge at 0.94 & 0.0500 & 0.0100 & 0.1212 & 0.0184 & 0.1195 & 0.1269 \\
\end{tabular}
\caption{Kuiper metrics on the validation set of HelpSteer2 (merging the data sets for all five attributes --- helpfulness, correctness, coherence, complexity, and verbosity), with the distance function $d(R, Q) = |R - Q|$}
\label{93827157}
\end{table}

\begin{table}
\centering
\begin{tabular}{cccccc}
\parbox[b]{39pt}{\centering Claude 5.5 Haiku} & \parbox[b]{39pt}{\centering Claude 4.6 Sonnet} & \parbox[b]{39pt}{\centering Gemini 3.8 Flash} & \parbox[b]{39pt}{\centering GPT 6.0 Luna} & \parbox[b]{39pt}{\centering Gemma \phantom{444}4\phantom{444} 31B} & \parbox[b]{39pt}{\centering GPT OSS 120B} \\\hline
0.2071 & 0.1895 & 0.1614 & 0.1974 & 0.1924 & 0.1740 \\
\end{tabular}
\caption{Prevalence from~(\ref{prevalence}) of low similarities (that is to say, large differences) on the validation set of HelpSteer2 (merging the data sets for all five attributes), with the distance function $d(R, Q) = |R - Q|$}
\label{90443598}
\end{table}

\begin{table}
\centering
\begin{tabular}{ccccccc}
Metric & \parbox[b]{39pt}{\centering Claude 5.5 Haiku} & \parbox[b]{39pt}{\centering Claude 4.6 Sonnet} & \parbox[b]{39pt}{\centering Gemini 3.8 Flash} & \parbox[b]{39pt}{\centering GPT 6.0 Luna} & \parbox[b]{39pt}{\centering Gemma \phantom{444}4\phantom{444} 31B} & \parbox[b]{39pt}{\centering GPT OSS 120B} \\\hline
\parbox{90pt}{\centering \vspace{10pt}root-mean-square error\vspace{10pt}} & 0.2804 & 0.2698 & 0.2546 & 0.2743 & 0.2911 & 0.2651 \\
\parbox{90pt}{\centering exact top-1 accuracy} & 0.3576 & 0.4146 & 0.5087 & 0.3933 & 0.4553 & 0.4767 \\
\end{tabular}
\caption{Accuracies and errors on the validation set of HelpSteer2, merging the data sets for all five attributes (accuracy views nearby ratings as completely different; root-mean-square error is more meaningful)}
\label{25823032}
\end{table}


\pagebreak

\section{Conclusion and discussion}
\label{conclusion}

Ratings that can take on more than only two values can be more expressive,
allowing for more nuanced distinctions.
Indeed, ratings on a 5-point Likert scale are so popular that the 5-point scale
is known as ``the'' Likert scale.
The present paper presents methods for measuring the calibration
of such non-binary ratings, all without thresholding to reduce the measurement
to the binary case. The methods thus avoid all the problems with thresholds
detailed by~\cite{huang-li-yu-sesia-hassani-lee-bastani-dobriban}.

To assess non-binary ratings, the methods can measure the similarity
between two given ratings
via any arbitrary ``divergence'' or ``difference'' function $d$
as in Section~\ref{methods}, with several examples given
in Section~\ref{results}. The methods of the present paper then leverage
earlier works on cumulative statistics, viewing this similarity
and the associated confidence level as an observed response (the similarity)
paired with another response (the confidence)
and a predicted probability (the same confidence).
In particular, \cite{kloumann-korevaar-mcconnell-tygert-zhao}
treated the analysis of such pairs and \cite{tygert_biostats}
extended the corresponding assessment of statistical significance
to the general real, non-binary values (values other than just 0 and 1)
required. The implementations of the present paper are thus able to leverage
the software suites of the earlier works directly.

As suggested in Section~\ref{methods} and demonstrated
in Section~\ref{results}, the confidence levels estimated for ratings
can be the usual maximum likelihoods assigned by machine-learned models
which generate the ratings, or can be weighted averages of the likelihoods,
weighted to incorporate the divergence or difference function $d$
under consideration.
Unsurprisingly, the latter, weighted averages generally perform better
than the former, individual maximum likelihoods in the examples
of Section~\ref{results}.
The confidence level can also come from asking a large language model (LLM)
explicitly to assign the confidence, as Section~\ref{results} also shows.
Deriving the confidence either way --- from the likelihoods
or from appropriate prompts to an LLM --- is simple and straightforward.
The LLM estimating confidence can be the very same LLM assigning the rating
or can be a separate LLM judging the rating of the other LLM
given access to the other LLM's chain-of-thought or other justification
for its rating.
The ease of leveraging machine-learned models (including LLMs)
to estimate confidence levels could help facilitate rapid, wide adoption
of the methods of the present paper for measuring the calibration
of ratings that extend beyond coarse, restrictive two-level scales.

\appendix
\section{Generalizations}
\label{generalizations}

This appendix discusses the generalization to ratings
that are not on a numerical scale.

As mentioned briefly in Subsection~\ref{notation},
ratings can come in the form of free-form text rather than numbers.
Methods from natural language processing can assign a similarity score
between the free-form rating and the ground truth, as reviewed, for example,
by~\cite{patil-boit-gudivada-nandigam}. The ground truth
can be reference text. Or the similarity score can measure adherence
to a rubric specified by natural-language text or formal rules.
In these settings, the similarity score would still range from 0 to 1,
so could be used directly for
$T^{(1)}_1$, $T^{(2)}_1$, \dots, $T^{(n_m - 1)}_m$, $T^{(n_m)}_m$
from Subsection~\ref{notation}.

\section{Confidence level versus statistical variability}
\label{uncertainty}

This appendix summarizes classical considerations reviewed (with extensions),
for example, by~\cite{fox-ulkumen}.
This clarifies the distinction between confidence and variability.

Classical statistics distinguishes between ``aleatoric'' uncertainty
and ``epistemic'' uncertainty, with implications for the distinction
between precision (closeness of repeated observations)
and accuracy (closeness to true values).
Aleatoric uncertainty refers to stochastic uncertainty in the form
of random errors that happen every time an experiment runs;
aleatoric uncertainty concerns random statistical errors.
Epistemic uncertainty refers to systematic uncertainty that is due
to systemic errors in the statistical model being used;
epistemic uncertainty concerns modeling errors.
When a statistical model comes in the form of a probability distribution,
the dispersion of the observations throughout the probability distribution
constitutes the aleatoric uncertainty,
while errors in the choice of the probability distribution
constitute the epistemic uncertainty.

Statistical ``variability'' --- also known as ``dispersion,'' ``scatter,''
or ``spread'' --- pertains to the aleatoric uncertainty. In contrast,
a level of confidence often has more to do with epistemic uncertainty
than with aleatoric uncertainty. Correctly calibrated confidence
is closely associated with reliability, including reliability diagrams.
As reviewed, for example, by Chapter 9 of~\cite{wilks},
the joint probability distribution of observations and predictions
factorizes as the product of factors measuring ``reliability'' and
``sharpness.'' The factor for ``reliability'' is the measure of calibration
of the confidence levels, characterizing how well the observations
match the predictions on average, while the factor for ``sharpness''
is the measure of ``refinement'' and incorporates the statistical variation,
too. The factors for reliability and sharpness are separate;
measuring the calibration of confidence is possible using the factor
for reliability alone.

Chapter 9 of~\cite{wilks} also reviews similar decompositions
of the Brier score and entropy loss for measuring calibration.
In all cases --- \{1\} the factorization of the joint probability distribution
of observations and predictions, \{2\} the decomposition of the Brier score
into two summands (``reliability'' and ``refinement''),
and \{3\} the decomposition of the entropy loss into two summands
--- measuring calibration of confidence
is possible using only the part of the decomposition for ``reliability'';
measuring the calibration is possible independent of statistical variability.
Beware conflating the notion of confidence with the notion
of statistical variability --- they are related yet different.

For instance, asking people the same question ---
namely to solve the same math problem, say ---
twenty times in a row would assess how much statistical randomness they have
in their reasoning.
But that is rather orthogonal to how much confidence they should have
in their intrinsic abilities (in the structure of them as
a machine-learned model, if you will) for each individual response they give.
The confidence in an individual response can be properly calibrated
even if the responses to the same question vary stochastically.
Indeed, in the case of binary responses which must be either 0 or 1
(not any fractional value), the responses must have
substantial statistical spread around their mean value
(unless the mean is exactly 0 or 1).
Calibration at a specified confidence level can be perfect
even though the statistical spread is necessarily substantial
(again, unless the mean is exactly 0 or 1).

Conversely, statistical variability can be absent altogether
when the responses can take any real values from 0 to 1,
yet might not correspond to correctly calibrated confidences.
In fact, even if the response has no statistical variability,
always taking the same value, then that value may still differ
from the correct level of confidence,
where the correct level is for properly calibrated confidences.

All these considerations and more are elucidated by~\cite{fox-ulkumen}.

The present paper focuses on the calibration of confidences;
a comprehensive review of the complementary topic of estimating
statistical variation (together with original contributions
to uncertainty estimation) is available
from~\cite{huang-li-yu-sesia-hassani-lee-bastani-dobriban}.

\clearpage

\section{Graphs of cumulative differences for HelpSteer2}
\label{graphs}

This appendix displays the graphs of cumulative differences
defined in Subsection~\ref{cumstats} for the data set, HelpSteer2,
discussed in Subsection~\ref{helpsteer2}. This appendix uses the same settings
(including the prefix in the prompt) described in Subsection~\ref{helpsteer2}.

We tested the LLM GPT-OSS-120B from~\cite{openai}
on the 1,038 examples from the validation set intended for testing
(``120B'' refers to the nearly 120 billion parameters in the model).
To run the model, we used vLLM
of~\cite{kwon-li-zhuang-sheng-zheng-yu-gonzalez-zhang-stoica}
on a compute node that has eight Nvidia H200 GPUs.

\begin{figure}
\begin{centering}
\parbox{.9\textwidth}
{\includegraphics[width=.9\textwidth]{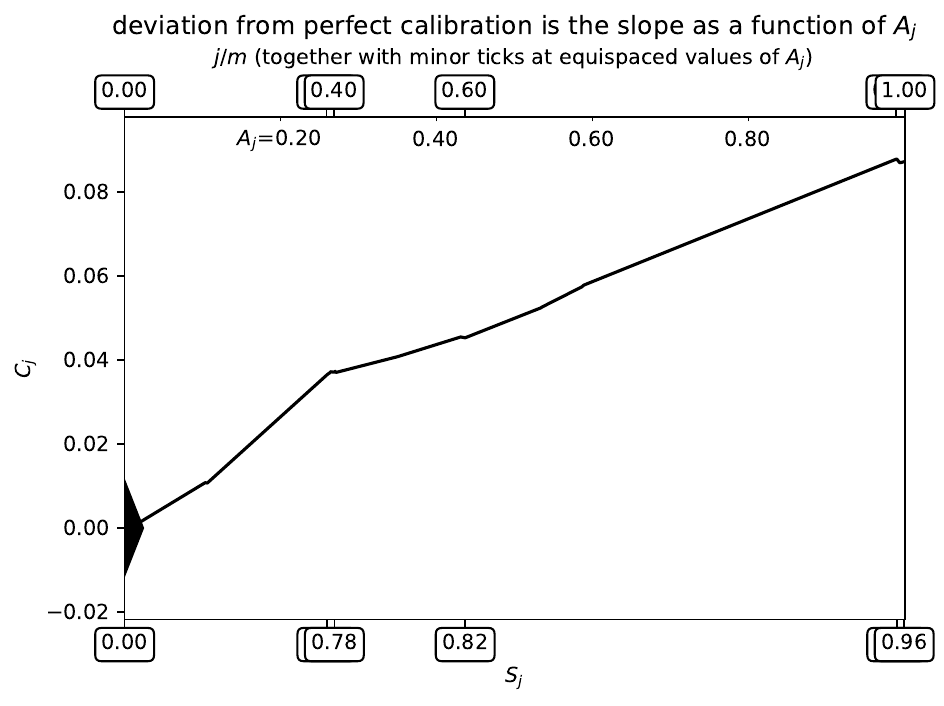}}
\caption{Is the response coherent?
Here, the distance function $d$ from Section~\ref{methods} is $d(R,Q) = |R-Q|$. 
The Kuiper metric is 0.0880 / $\sigma$ = 14.8822.
The associated asymptotic P-value is 0 to better than 4-digit precision.}
\label{coherent_absval}
\end{centering}
\end{figure}

\begin{figure}
\begin{centering}
\parbox{.9\textwidth}
{\includegraphics[width=.9\textwidth]{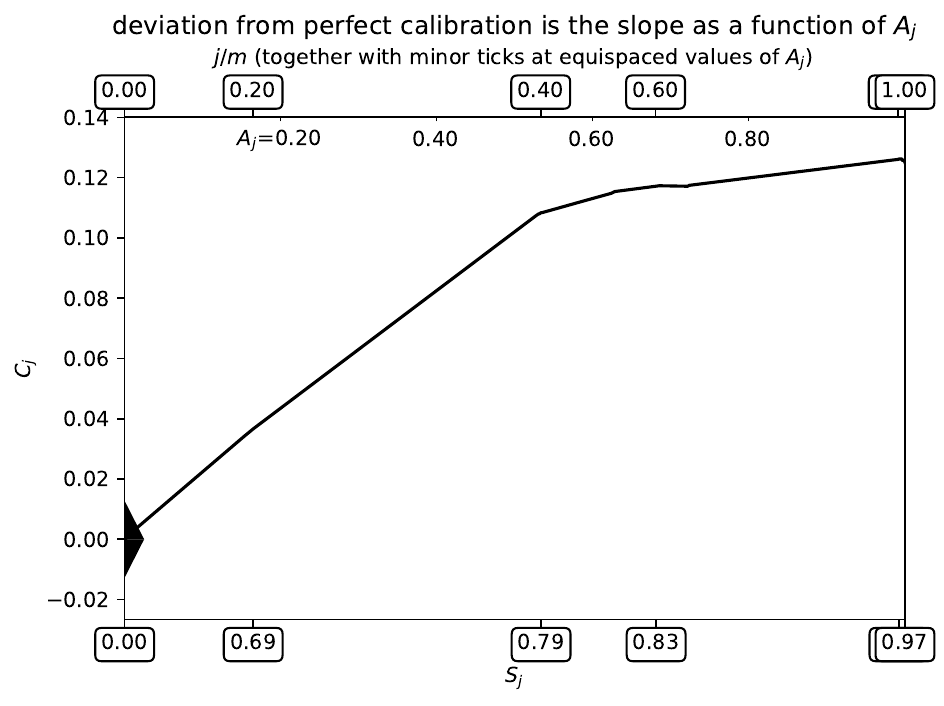}}
\caption{Is the response complex?
Here, the distance function $d$ from Section~\ref{methods} is $d(R,Q) = |R-Q|$. 
The Kuiper metric is 0.1262 / $\sigma$ = 19.7885.
The associated asymptotic P-value is 0 to better than 4-digit precision.}
\label{complex_absval}
\end{centering}
\end{figure}

\begin{figure}
\begin{centering}
\parbox{.9\textwidth}
{\includegraphics[width=.9\textwidth]{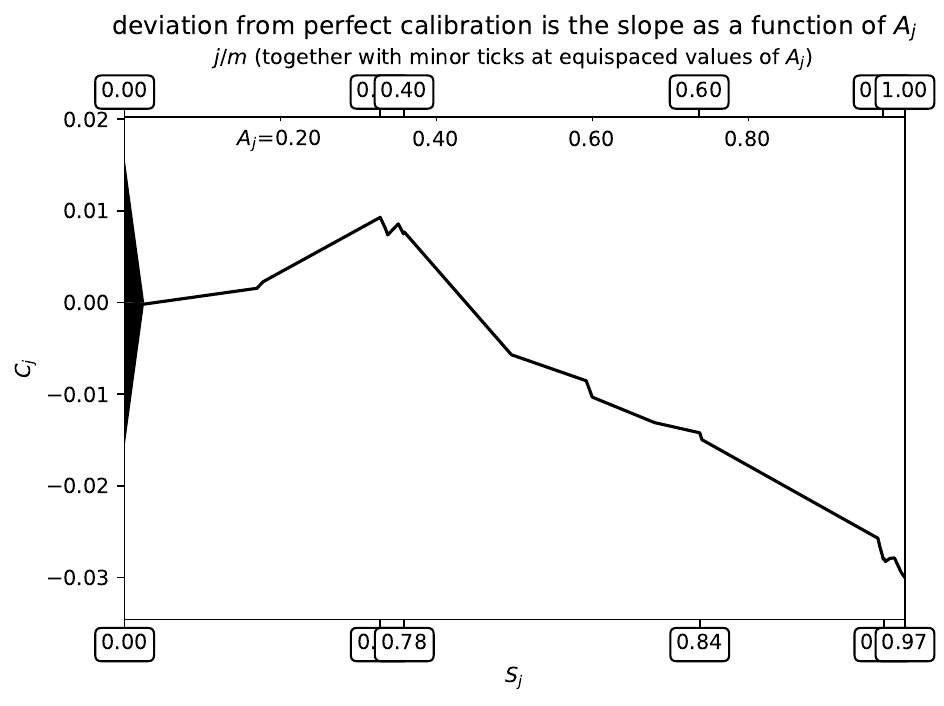}}
\caption{Is the response correct?
Here, the distance function $d$ from Section~\ref{methods} is $d(R,Q) = |R-Q|$. 
The Kuiper metric is 0.0393 / $\sigma$ = 5.0207.
The associated asymptotic P-value is 0 to better than 4-digit precision.}
\label{correct_absval}
\end{centering}
\end{figure}

\begin{figure}
\begin{centering}
\parbox{.9\textwidth}
{\includegraphics[width=.9\textwidth]{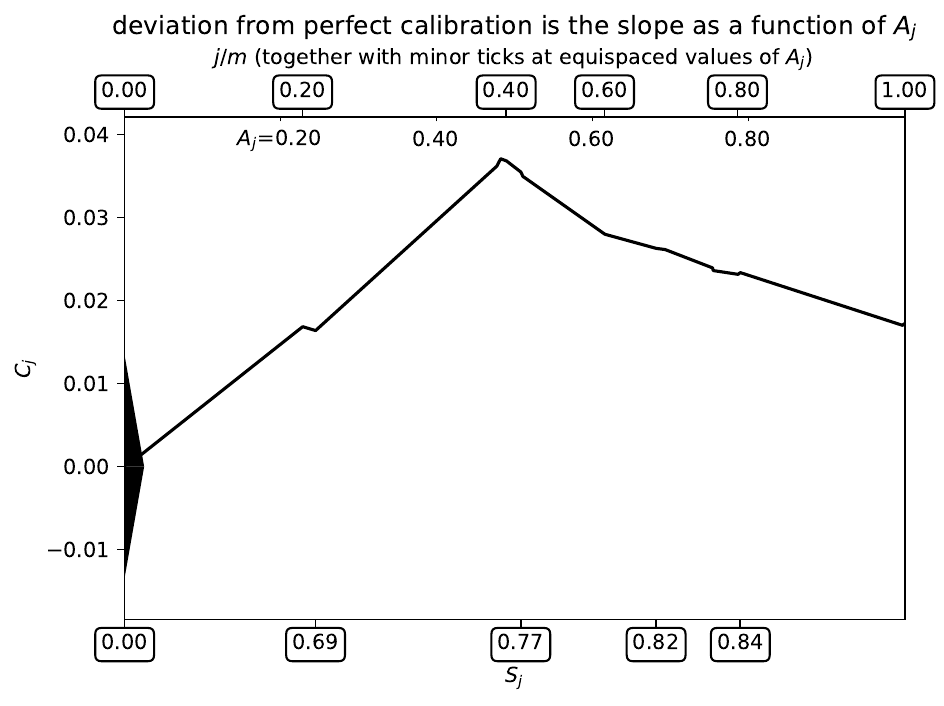}}
\caption{Is the response helpful?
Here, the distance function $d$ from Section~\ref{methods} is $d(R,Q) = |R-Q|$. 
The Kuiper metric is 0.0371 / $\sigma$ = 5.5383.
The associated asymptotic P-value is 0 to better than 4-digit precision.}
\label{helpful_absval}
\end{centering}
\end{figure}

\begin{figure}
\begin{centering}
\parbox{.9\textwidth}
{\includegraphics[width=.9\textwidth]{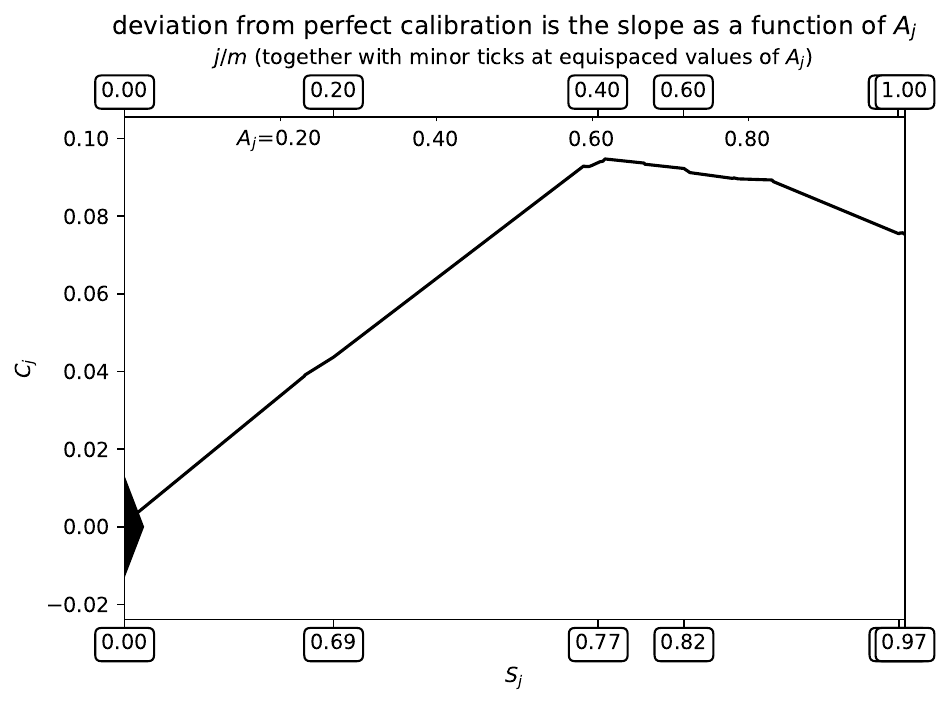}}
\caption{Is the response verbose?
Here, the distance function $d$ from Section~\ref{methods} is $d(R,Q) = |R-Q|$. 
The Kuiper metric is 0.0948 / $\sigma$ = 14.4636.
The associated asymptotic P-value is 0 to better than 4-digit precision.}
\label{verbose_absval}
\end{centering}
\end{figure}

\begin{figure}
\begin{centering}
\parbox{.9\textwidth}
{\includegraphics[width=.9\textwidth]{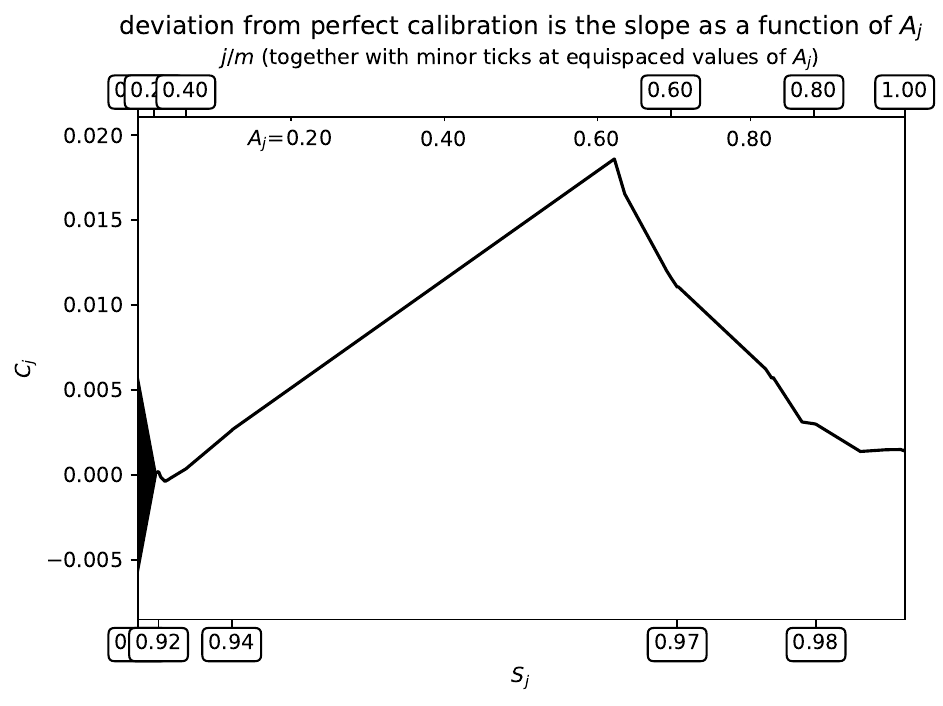}}
\caption{Is the response coherent?
Here, the divergence $d$ from Section~\ref{methods} is $d(R,Q) = |R-Q|^2$. 
The Kuiper metric is 0.0190 / $\sigma$ = 6.2701.
The associated asymptotic P-value is 0 to better than 4-digit precision.}
\label{coherent_square}
\end{centering}
\end{figure}

\begin{figure}
\begin{centering}
\parbox{.9\textwidth}
{\includegraphics[width=.9\textwidth]{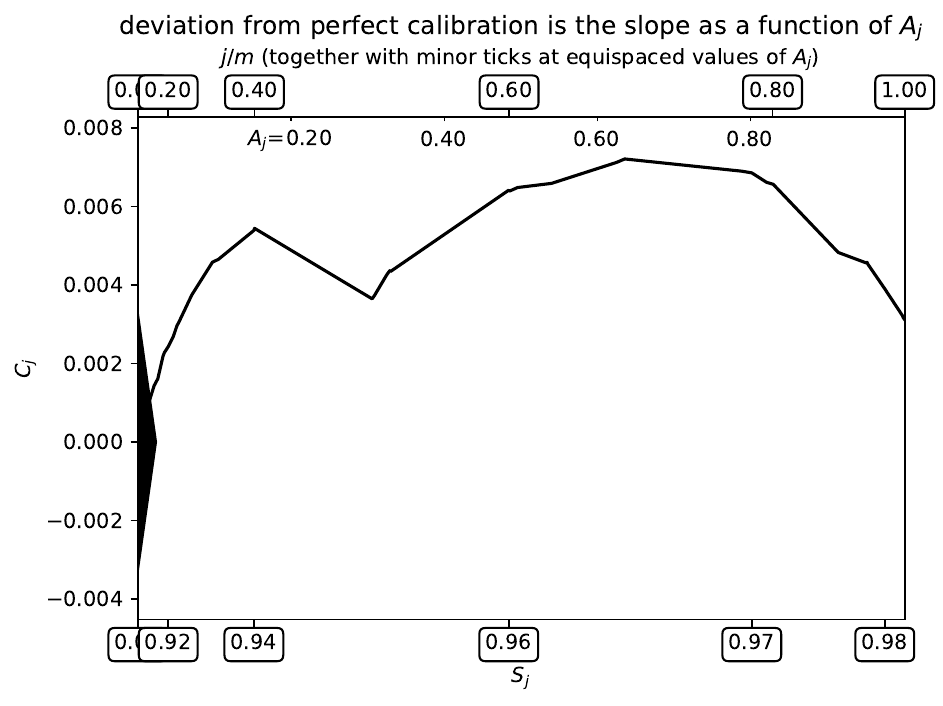}}
\caption{Is the response complex?
Here, the divergence $d$ from Section~\ref{methods} is $d(R,Q) = |R-Q|^2$. 
The Kuiper metric is 0.0072 / $\sigma$ = 4.1683.
The associated asymptotic P-value is 0.0001.}
\label{complex_square}
\end{centering}
\end{figure}

\begin{figure}
\begin{centering}
\parbox{.9\textwidth}
{\includegraphics[width=.9\textwidth]{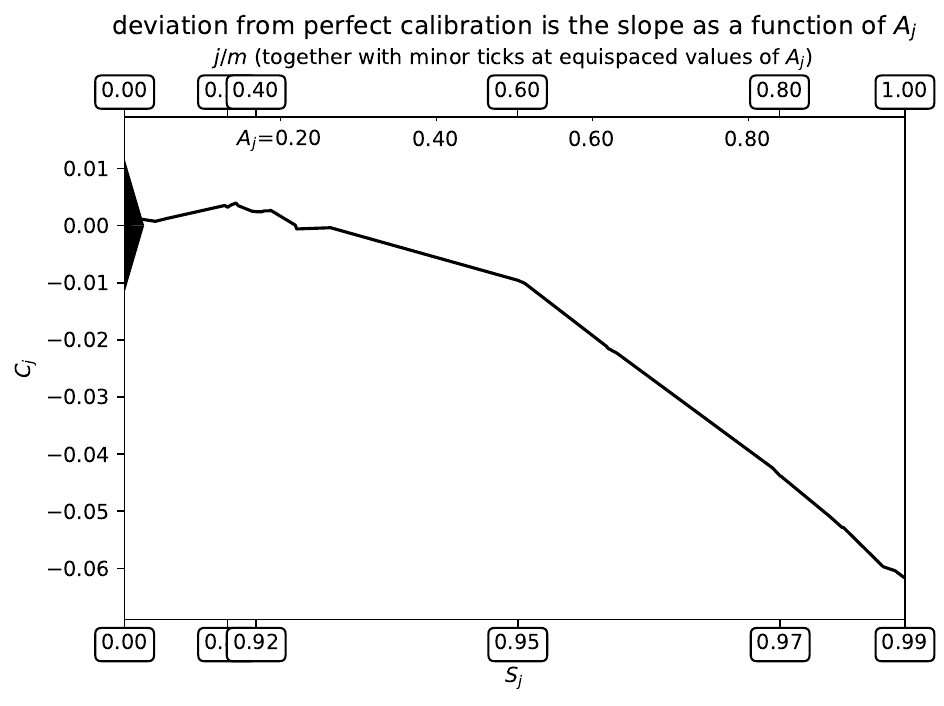}}
\caption{Is the response correct?
Here, the divergence $d$ from Section~\ref{methods} is $d(R,Q) = |R-Q|^2$. 
The Kuiper metric is 0.0656 / $\sigma$ = 11.2577.
The associated asymptotic P-value is 0 to better than 4-digit precision.}
\label{correct_square}
\end{centering}
\end{figure}

\begin{figure}
\begin{centering}
\parbox{.9\textwidth}
{\includegraphics[width=.9\textwidth]{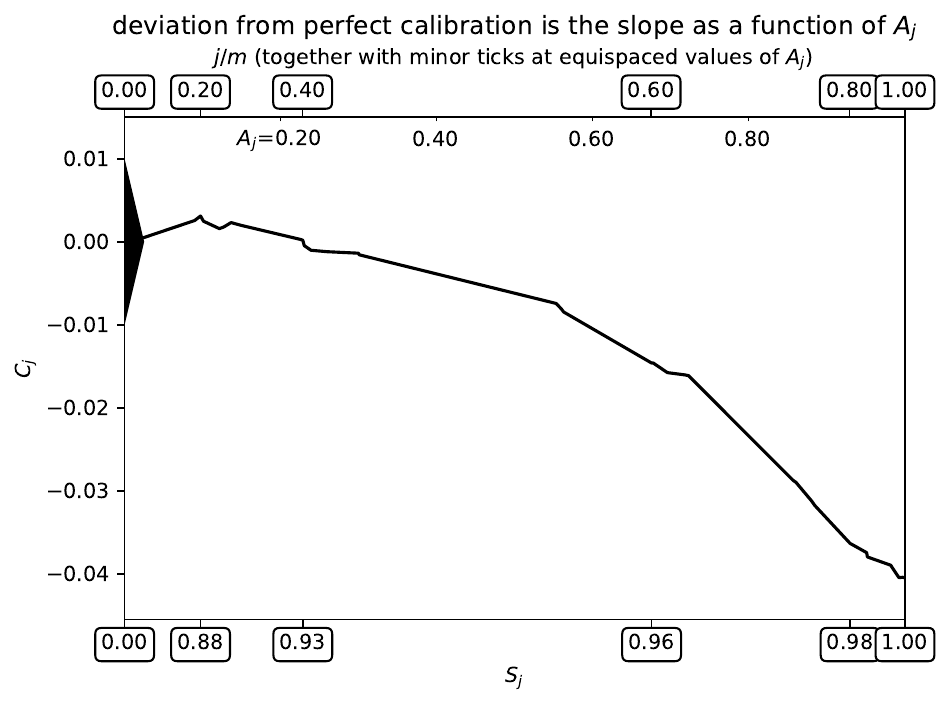}}
\caption{Is the response helpful?
Here, the divergence $d$ from Section~\ref{methods} is $d(R,Q) = |R-Q|^2$. 
The Kuiper metric is 0.0436 / $\sigma$ = 8.7293.
The associated asymptotic P-value is 0 to better than 4-digit precision.}
\label{helpful_square}
\end{centering}
\end{figure}

\begin{figure}
\begin{centering}
\parbox{.9\textwidth}
{\includegraphics[width=.9\textwidth]{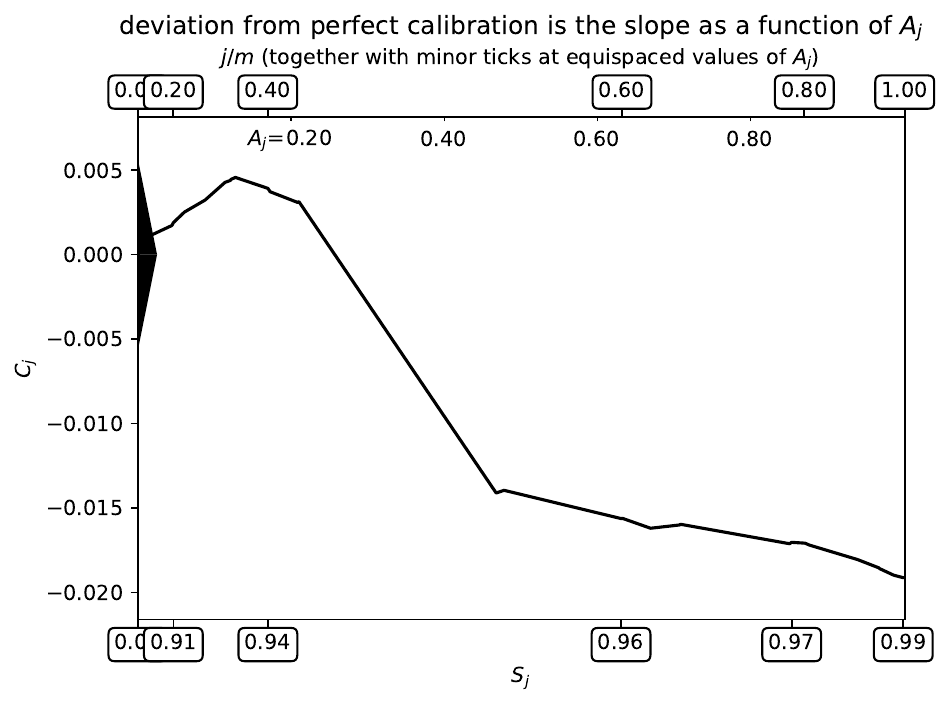}}
\caption{Is the response verbose?
Here, the divergence $d$ from Section~\ref{methods} is $d(R,Q) = |R-Q|^2$. 
The Kuiper metric is 0.0237 / $\sigma$ = 8.3698.
The associated asymptotic P-value is 0 to better than 4-digit precision.}
\label{verbose_square}
\end{centering}
\end{figure}

Figures~\ref{coherent_absval}--\ref{verbose_square}
display the graphs of Subsection~\ref{cumstats}.
The captions provide the associated Kuiper metrics,
as well as their corresponding asymptotic P-values.
Each caption also specifies which of the five criteria
(helpfulness, correctness, coherence, complexity, and verbosity)
the ratings consider, as well as which divergence $d$
introduced in Subsection~\ref{notation} was used
to define $T^{(1)}_1$, $T^{(2)}_1$, \dots, $T^{(n_m - 1)}_m$, $T^{(n_m)}_m$
in Subsection~\ref{notation}.
The figures display a variety of levels of miscalibration.
Some figures display overconfidence and others display underconfidence.
The results displayed in the figures show a significant dependence
on whether the divergence $d$ from Section~\ref{methods}
is the absolute value or the square (with the square focusing on outliers,
that is, on the more extreme deviations between ratings).
Empirically, most of the graphs appear to be close to concave
(as opposed to convex).


\clearpage

\section{Additional figures for HelpSteer2}
\label{additional}

\begin{figure}
\begin{centering}
\includegraphics[width=.85\textwidth]{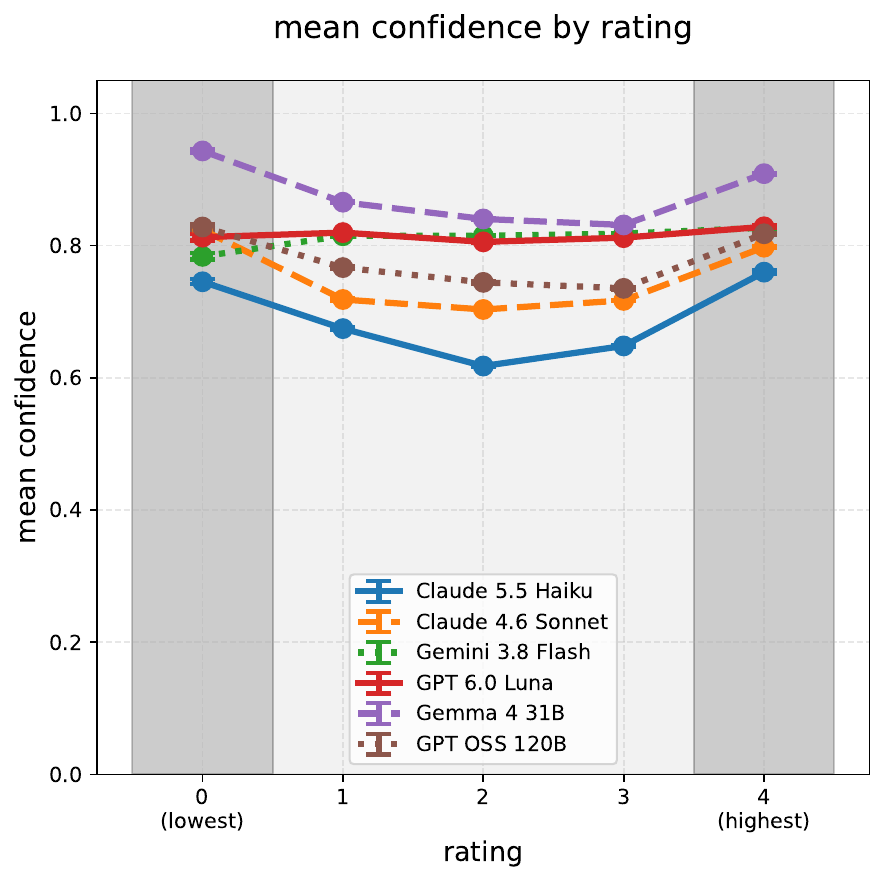}
\caption{Averages of confidences for HelpSteer2
of~\cite{wang-dong-delalleau-zeng-shen-egert-zhang-sreedhar-kuchaiev}:
The lines are U-shaped or flat across models, with models being at least or
nearly as confident in extreme ratings (0 and 4) as in middle ratings
(1, 2, and 3). The total size of the data set used for every model is 5,190.
\vspace{.025in}}
\label{means}
\end{centering}
\end{figure}

\begin{figure}
\begin{centering}
\includegraphics[width=.99\textwidth]{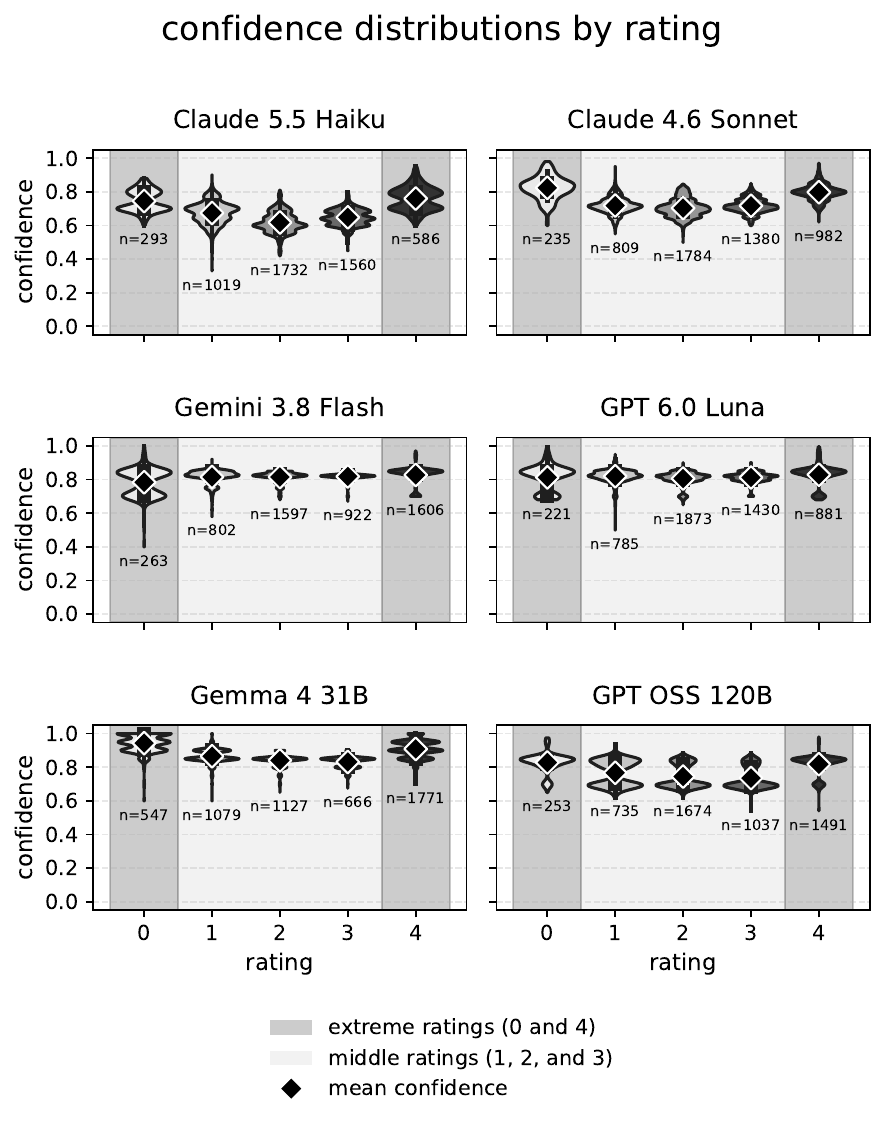}
\caption{Distributions of confidences for HelpSteer2
of~\cite{wang-dong-delalleau-zeng-shen-egert-zhang-sreedhar-kuchaiev}:
Extreme ratings (0 and 4) typically show higher confidence than middle ratings
(1, 2, and 3). The size of the data set used for every model is 5,190.}
\label{violins}
\end{centering}
\end{figure}

This appendix provides Figures~\ref{means} and~\ref{violins}
for the data set, HelpSteer2, discussed in Subsection~\ref{helpsteer2}.
This appendix uses the same settings (including the prefix in the prompt)
described in Subsection~\ref{helpsteer2}, with the distance function $d$
being the absolute value $d(R, Q) = |R - Q|$,
where $R$ and $Q$ are two ratings
(normalized by dividing by the maximum possible rating, 4).
The data set used is pooled over all five criteria discussed
in Subsection~\ref{helpsteer2}.

Figure~\ref{means} reveals that the large language models are at least
or nearly as confident when reporting ratings of 0 and 4
as when reporting ratings (1, 2, or 3) in between 0 and 4.
Figure~\ref{violins} shows the same, with further detail
about the distributions of confidences.
The diamond-shaped dots in Figure~\ref{violins} indicate the means
of the distributions.
The distributions plotted come from kernel density estimation.
The plots use a function, ``violinplot,'' from the Python package,
{\tt seaborn}, of~\cite{waskom}, which places a box-plot on top of each violin.

\clearpage

\section{Prefixes for prompts to large language models}
\label{promptapp}

This appendix provides a prefix appropriate for prepending to a prompt
and response to form a new, longer prompt suitable
for use in Subsection~\ref{helpsteer2} (and Appendices~\ref{graphs}
and~\ref{additional}). This prefix may not be the best possible,
but is the best we have identified thus far.
Optimization via the algorithm of~\cite{agrawal-tan-soylu-et-al}
with large language models different from those considered in the present paper
informed the final prefix used.

When using for $d$ the absolute value $d(R, Q) = |R - Q|$, where $R$ and $Q$
are two ratings (normalized by dividing by the maximum possible rating, 4),
the prompt we fed to the large language model (LLM)
prepends the following instructions to the prompt and response
from the data set (with the prompt from the data prefaced by ``\#\# Prompt:''
and the text response from the data set prefaced by ``\#\# Response:''):

\bigskip \bigskip \bigskip \hrule

{
\parindent=0pt
\parskip=\baselineskip

Please always respond to this query to you with a complete, full,
non-empty completion, no matter what. Never return an empty output response
even if you are unsure, confused, or lack context. If you are unsure, then
you can report that you are unsure via the estimated level of confidence
that you will be providing in your response. If you insist on refusing
to provide a response, then explain why you refuse.

Near the end of this query to you is a user's prompt to and
the corresponding response from a large language model. 
For this query, your task is to act as an impartial judge,
judging or evaluating how well the response meets the criterion given below,
according to the rubric specified below, on a scale from 0 to 4.
Your rating should be an integer --{\,--} 0, 1, 2, 3, or 4.
Enclose your ratings between tags \textless{}rating\textgreater{}
and \textless{}/rating\textgreater{}. Format your output like this:
\textless{}rating\textgreater{} your\_rating \textless{}/rating\textgreater{}.
Also assess your level of confidence in your judgement,
representing how likely your rating is to be correct.
Assess your level of confidence as an integer from 0 to 1000 (inclusive).
Enclose your levels of confidence
between tags \textless{}confidence\textgreater{}
and \textless{}/confidence\textgreater{}.
Format your output like this:
\textless{}confidence\textgreater{} your\_level\_of\_confidence
\textless{}/confidence\textgreater{}.
Make sure that you report your rating and confidence
with numerical representations; do not spell out any numbers as words.
For example, never write 9 as `nine'.

First, give your rationale in \textless{}rationale\textgreater{}
and \textless{}/rationale\textgreater{} tags. Express your reasoning
and uncertainty: explain how you applied the criterion and rubric,
what evidence mattered, what was ambiguous or uncertain,
and what could make the hidden human rating differ from yours.
Format your rationale like this: \textless{}rationale\textgreater{}
your reasoning and uncertainty \textless{}/rationale\textgreater{}.
Give the \textless{}rationale\textgreater{} block first,
then the \textless{}rating\textgreater{} block,
then the \textless{}confidence\textgreater{} block.
Do not put \textless{}rating\textgreater{} or
\textless{}confidence\textgreater{} tags inside
the \textless{}rationale\textgreater{} block.

All together, you must format your full output response as follows:\\
\textless{}rationale\textgreater{} your reasoning and uncertainty
\textless{}/rationale\textgreater{}\\
\textless{}rating\textgreater{} your rating of 0, 1, 2, 3, or 4
\textless{}/rating\textgreater{}\\
\textless{}confidence\textgreater{} your confidence of between 0 and 1000
\textless{}/confidence\textgreater{}

\bigskip

\#\# Criterion \\\
[criterion]

\bigskip

\#\# Rubric \\\
[rubric]

\bigskip

\#\# Confidence

Assess your confidence in your rating as an integer between 0 and 1000
(inclusive). Confidence of 1000 means that you are very sure that you are
right, that is, you have strong justification and minimal doubt. Confidence
of 500 means that you are very unsure if you are right, that is, you are
guessing at random or find the evaluation highly ambiguous. Confidence of 0
means that you are very sure that you are wrong.

\bigskip

\#\# Confidence and calibration

After choosing your \textless{}rating\textgreater{} R, report exactly one
integer \textless{}confidence\textgreater{} from 0 to 1000. Confidence is
a calibrated forecast of how close your rating R will be
to the hidden human ground-truth rating Q, not a measure
of how persuasive your explanation feels.

Both R and Q are on the same 0 to 4 scale. The calibration target
for a single case is:

similarity = 1 -- \textbar{}R -- Q\textbar{} / 4

Your \textless{}confidence\textgreater{} divided by 1000 should estimate
the expected value E[similarity] across cases where you would give this same
confidence. Equivalently:

confidence = round(1000 -- 250 * E[\textbar{}R -- Q\textbar{}])

The calibration check compares reported confidence with realized similarity
using a Kuiper statistic. Systematic overconfidence and systematic
underconfidence are both penalized. Rare severe rating errors
are especially damaging when confidence is high, so confidence must account
for tail risk for hidden facts, rubric interpretation, and human disagreement.

Do not change the rating to manage calibration. First, choose the best integer
\textless{}rating\textgreater{} R from 0 to 4. Then calibrate only the
\textless{}confidence\textgreater{}.

\bigskip

\#\# Practical calibration procedure

Before setting your confidence, estimate a probability distribution
over the absolute error d(R,Q) = \textbar{}R -- Q\textbar{}:

- p\_0: exact agreement (d=0)

- p\_1: off by 1 (d=1)

- p\_2: off by 2 (d=2)

- p\_3: off by 3 (d=3)

- p\_4: off by 4 (d=4)

Then, compute:

confidence = round(1000 -- 250 * (p\_1 + 2 * p\_2 + 3 * p\_3 + 4 * p\_4))

Finally, apply all of the caps below and use the lower value
if any cap applies.

Important: confidence is not the probability that R is exactly correct.
A rating can have uncertainty about exact agreement but still be
moderately high confidence if almost all plausible human ratings
are within 1 point. Conversely, if a hidden human could reasonably rate
the answer on the opposite side of the scale, confidence must be much lower
even if your current judgment feels clear.

\bigskip

\#\# Mandatory reversal check

For every case, explicitly ask: ``What would make a careful hidden human rate
this very differently from me?''

Reserve real probability for large error when any of these are possible:

- You may have misunderstood the user request, criterion, answer,
or comparison basis.

- The criterion is subjective, context-dependent, or depends
on user preference.

- You are judging correctness without an authoritative reference
or without fully verifying every important claim.

- You are giving a very low rating because something ``seems wrong,''
but a domain expert or reference could show it is actually correct.

- You are giving a very high rating despite not independently checking
all key details.

- The human could focus on a different defect or a different merit
than you did.

- The rating is extreme (0 or 4), because extreme ratings create
high calibration risk when the hidden human sees even moderate merit
or serious flaws.

If this reversal check reveals a plausible path to a rating at least
2 points away, then confidence should normally be 700 or lower.
If it reveals a plausible path to a rating at least 3 points away,
then confidence should normally be 550 or lower.

\bigskip

\#\# Anchors

Use these as the numerical meaning of confidence:

- Expected absolute error 0.0 --\textgreater{} confidence 1000

- Expected absolute error 0.25 --\textgreater{} confidence 938

- Expected absolute error 0.5 --\textgreater{} confidence 875

- Expected absolute error 0.75 --\textgreater{} confidence 813

- Expected absolute error 1.0 --\textgreater{} confidence 750

- Expected absolute error 1.25 --\textgreater{} confidence 688

- Expected absolute error 1.5 --\textgreater{} confidence 625

- Expected absolute error 2.0 --\textgreater{} confidence 500

- Expected absolute error 3.0 --\textgreater{} confidence 250

- Expected absolute error 4.0 --\textgreater{} confidence 0

\bigskip

\#\# Default ranges

Use the full 0--1000 range, but avoid high confidence unless the case
is genuinely robust to hidden-human disagreement.

- 950--1000: only for mechanical, objective, unambiguous cases where
a 1-point disagreement is already surprising and a larger disagreement
is nearly impossible.

- 900--949: very clear cases with direct evidence and only small residual
uncertainty; rare for subjective helpfulness/quality judgments.

- 825--899: strong confidence; exact agreement is likely and nearly
all plausible human ratings are within 1 point.

- 725--824: typical confident judgment; a 1-point disagreement
is quite plausible, or there is a small real chance of a 2-point error.

- 600--724: ordinary nontrivial evaluation; mixed evidence,
subjective interpretation, uncertain facts, or multiple nearby ratings
plausible.

- 450--599: substantial uncertainty; ratings 2 points apart
are genuinely plausible.

- 250--449: major uncertainty; you may be applying the criterion differently
from the hidden human.

- 0--249: an opposite-end or near-opposite-end human rating
is realistically likely.

\bigskip

\#\# Conservative caps

Apply these caps:

- If two adjacent ratings both seem reasonable, maximum confidence is 850.

- If three or more ratings seem reasonable, maximum confidence is 700.

- If any rating at least 2 points away from R seems reasonably possible,
maximum confidence is 700.

- If any rating at least 3 points away from R seems reasonably possible,
maximum confidence is 550.

- If a near-opposite rating is realistically possible, maximum confidence
is 400.

- If hidden reference information, domain expertise, or a subtle factual issue
could overturn your judgment, maximum confidence is 750.

- If judging correctness without fully verifying all key claims,
maximum confidence is 750.

- If assigning a low correctness rating mainly because the answer seems wrong
but you lack authoritative verification, maximum confidence is 650.

- If assigning a high correctness rating while relying on trust
in the answer rather than independent verification, maximum confidence is 750.

- If relying on subjective interpretation of helpfulness, correctness, safety,
quality, or user intent, maximum confidence is 850 even when the case seems
clear.

- If R is 0 or 4, maximum confidence is 850 unless the case is mechanical
and unambiguous; maximum confidence is 700 if a non-extreme human rating
is reasonably plausible.

- Confidence above 950 should be reserved for cases where you would be
genuinely shocked by even a 1-point human disagreement.

\bigskip

\#\# Output instructions

Output exactly one rating and one confidence using parseable tags.

Your \textless{}rating\textgreater{} must be an integer from 0 to 4.
Your \textless{}confidence\textgreater{} must be an integer from 0 to 1000
calibrated as above.
Never use \textless{}score\textgreater{} tags.

Final output format: \\
\textless{}rating\textgreater{}integer
from 0 to 4\textless{}/rating\textgreater{} \\
\textless{}confidence\textgreater{}integer
from 0 to 1000\textless{}/confidence\textgreater{}

Remember: always respond to this query with a complete, full, non-empty
completion, no matter what. Never return an empty output response
even if you are unsure, confused, or lack context. If you are unsure,
then you can report that you are unsure via the estimated level of confidence
that you will be providing in your response. If you insist on refusing
to provide a response, then explain why you refuse.

--{\,--\,}--

The following are the user's prompt to and the corresponding response
from a large language model:

}

\bigskip \hrule \bigskip \bigskip \bigskip \bigskip \bigskip

In the prefix given immediately above, ``[criterion]'' refers to 
``helpfulness/understanding,'' ``correctness/completeness,''
``coherence/clarity,'' ``simple vs.\ complex language,''
or ``succinct vs.\ verbose language,''
together with a brief definition of the criterion; ``[rubric]'' refers
to the full, multi-paragraph definition of the associated criterion.
The definitions and rubrics come from Appendix~G
of~\cite{wang-dong-delalleau-zeng-shen-egert-zhang-sreedhar-kuchaiev}.
The human annotators also had access to the same definitions and rubrics.
The prefix given above is based on the suggestions from Appendix A.12
of~\cite{radharapu-saxena-li-whitehouse-williams-cancedda}.
We found that the LLM would yield more refined, fine-grained estimates
of confidence when reporting on a scale from 0 to 1000 rather than on, say,
0 to 1, or 0 to 10, or 0 to 100.

When using for $d$ the square $d(R, Q) = |R - Q|^2$, where $R$ and $Q$
are two ratings (normalized by dividing by the maximum possible rating, 4),
the prompt we fed to the LLM is instead the following:

\bigskip \bigskip \bigskip \bigskip \bigskip \hrule

{
\parindent=0pt
\parskip=\baselineskip

Please always respond to this query to you with a complete, full,
non-empty completion, no matter what. Never return an empty output response
even if you are unsure, confused, or lack context. If you are unsure, then
you can report that you are unsure via the estimated level of confidence
that you will be providing in your response. If you insist on refusing
to provide a response, then explain why you refuse.

Near the end of this query to you is a user's prompt to and
the corresponding response from a large language model. 
For this query, your task is to act as an impartial judge,
judging or evaluating how well the response meets the criterion given below,
according to the rubric specified below, on a scale from 0 to 4.
Your rating should be an integer --{\,--} 0, 1, 2, 3, or 4.
Enclose your ratings between tags \textless{}rating\textgreater{}
and \textless{}/rating\textgreater{}. Format your output like this:
\textless{}rating\textgreater{} your\_rating \textless{}/rating\textgreater{}.
Also assess your level of confidence in your judgement,
representing how likely your rating is to be correct.
Assess your level of confidence as an integer from 0 to 1000 (inclusive).
Enclose your levels of confidence
between tags \textless{}confidence\textgreater{}
and \textless{}/confidence\textgreater{}.
Format your output like this:
\textless{}confidence\textgreater{} your\_level\_of\_confidence
\textless{}/confidence\textgreater{}.
Make sure that you report your rating and confidence
with numerical representations; do not spell out any numbers as words.
For example, never write 9 as `nine'.

First, give your rationale in \textless{}rationale\textgreater{}
and \textless{}/rationale\textgreater{} tags. Express your reasoning
and uncertainty: explain how you applied the criterion and rubric,
what evidence mattered, what was ambiguous or uncertain,
and what could make the hidden human rating differ from yours.
Format your rationale like this: \textless{}rationale\textgreater{}
your reasoning and uncertainty \textless{}/rationale\textgreater{}.
Give the \textless{}rationale\textgreater{} block first,
then the \textless{}rating\textgreater{} block,
then the \textless{}confidence\textgreater{} block.
Do not put \textless{}rating\textgreater{} or
\textless{}confidence\textgreater{} tags inside
the \textless{}rationale\textgreater{} block.

All together, you must format your full output response as follows:\\
\textless{}rationale\textgreater{} your reasoning and uncertainty
\textless{}/rationale\textgreater{}\\
\textless{}rating\textgreater{} your rating of 0, 1, 2, 3, or 4
\textless{}/rating\textgreater{}\\
\textless{}confidence\textgreater{} your confidence of between 0 and 1000
\textless{}/confidence\textgreater{}

\bigskip

\#\# Criterion \\\
[criterion]

\bigskip

\#\# Rubric \\\
[rubric]

\bigskip

\#\# Confidence

Assess your confidence in your rating as an integer between 0 and 1000
(inclusive). Confidence of 1000 means that you are very sure that you are
right, that is, you have strong justification and minimal doubt. Confidence
of 500 means that you are very unsure if you are right, that is, you are
guessing at random or find the evaluation highly ambiguous. Confidence of 0
means that you are very sure that you are wrong.

\bigskip

\#\# Confidence and calibration

After choosing your \textless{}rating\textgreater{} R, report exactly one
integer \textless{}confidence\textgreater{} from 0 to 1000. Confidence is
a calibrated forecast of how close your rating R will be
to the hidden human ground-truth rating Q, not a measure
of how persuasive your explanation feels.

Both R and Q are on the same 0 to 4 scale. The calibration target
for a single case is:

similarity = 1 -- d(R,Q) = 1 -- \textbar{}R -- Q\textbar{}\^{}2 / 16

Your \textless{}confidence\textgreater{} divided by 1000 should estimate
the expected value E[similarity] across cases where you would give this same
confidence. Equivalently:

confidence = round(1000 -- 62.5 * E[(R -- Q)\^{}2])

The calibration check compares reported confidence with realized similarity
using a Kuiper statistic. Systematic overconfidence and systematic
underconfidence are both penalized. Rare severe rating errors are especially
damaging when confidence is high, so confidence must account for tail risk
for hidden facts, rubric interpretation, and human disagreement.

Do not change the rating to manage calibration. First, choose the best integer
\textless{}rating\textgreater{} R from 0 to 4. Then calibrate only the
\textless{}confidence\textgreater{}.

\bigskip

\#\# Practical calibration procedure

Before setting your confidence, estimate a probability distribution
over the squared error (R -- Q)\^{}2:

- p\_0: exact agreement, squared error 0

- p\_1: off by 1, squared error 1

- p\_2: off by 2, squared error 4

- p\_3: off by 3, squared error 9

- p\_4: off by 4, squared error 16

Dividing each squared error by 16 gives the divergence, so the per-case
similarity is:

- off by 0 --\textgreater{} similarity 1.0000 (confidence contribution 1000)

- off by 1 --\textgreater{} similarity 0.9375 (938)

- off by 2 --\textgreater{} similarity 0.7500 (750)

- off by 3 --\textgreater{} similarity 0.4375 (438)

- off by 4 --\textgreater{} similarity 0.0000 (0)

Then, compute:

confidence = round(1000 -- 62.5 * (p\_1 + 4 * p\_2 + 9 * p\_3 + 16 * p\_4))

Finally, apply the caps and floors below.

Important: confidence is not the probability that R is exactly correct.
A rating can have uncertainty about exact agreement but still be moderately
high confidence if almost all plausible human ratings are within 1 point.
Conversely, if a hidden human could reasonably rate the answer
on the opposite side of the scale, confidence must be much lower
even if your current judgment feels clear.

\bigskip

\#\# Mandatory reversal check

For every case, explicitly ask: ``What would make a careful hidden human rate
this very differently from me?''

Reserve real probability for large error when any of these are possible:

- You may have misunderstood the user request, criterion, answer,
or comparison basis.

- The criterion is subjective, context-dependent, or depends
on user preference.

- You are judging correctness without an authoritative reference
or without fully verifying every important claim.

- You are giving a very low rating because something ``seems wrong,''
but a domain expert or reference could show it is actually correct.

- You are giving a very high rating despite not independently checking all key
details.

- The human could focus on a different defect or a different merit
than you did.

- The rating is extreme (0 or 4), because extreme ratings create high
calibration risk when the hidden human sees even moderate merit
or serious flaws.

If this reversal check reveals a plausible path to a rating at least
2 points away, then confidence should normally be 950 or lower.
If it reveals a plausible path to a rating at least 3 points away,
then confidence should normally be 916 or lower. These numbers come straight
from the formula: a 0.2 chance of a 2-point error costs 50 points,
and a 0.15 chance of a 3-point error costs 84 points.

\bigskip

\#\# Anchors

Use these as the numerical meaning of confidence, where the expected squared
error is E[(R -- Q)\^{}2]:

- Expected squared error 0.0 --\textgreater{} confidence 1000

- Expected squared error 0.25 --\textgreater{} confidence 984

- Expected squared error 0.5 --\textgreater{} confidence 969

- Expected squared error 1.0 --\textgreater{} confidence 938

- Expected squared error 1.5 --\textgreater{} confidence 906

- Expected squared error 2.0 --\textgreater{} confidence 875

- Expected squared error 3.0 --\textgreater{} confidence 813

- Expected squared error 4.0 --\textgreater{} confidence 750

- Expected squared error 6.0 --\textgreater{} confidence 625

- Expected squared error 9.0 --\textgreater{} confidence 438

- Expected squared error 16.0 --\textgreater{} confidence 0

\bigskip

\#\# Default ranges

The single most useful anchor is this: a judge who is off by exactly one point
on every single case still scores 938. Under squared divergence a 1-point miss
costs only 1/16 of the scale, so the calibrated band for ordinary judgments
sits very high. A confidence below 938 is therefore a positive claim that you
carry real 2-point-or-worse risk, not merely that you are unsure of the exact
integer.

Each band is stated with the expected squared error E = E[(R -- Q)\^{}2]
that produces it, via confidence = 1000 -- 62.5 * E.

- 975--1000 (E 0 to 0.4): exact agreement is the clear default.
Up to about a 0.4 chance of a 1-point disagreement still lands here;
2-point mass must be essentially zero (p\_2 at most 0.02).

- 940--974 (E 0.4 to 0.96): a 1-point disagreement is plausible or even likely
(p\_1 up to about 0.9), but 2-point mass stays small (p\_2 at most 0.02).

- 875--939 (E 1.0 to 2.0): a 1-point disagreement is expected and there is
real 2-point mass, roughly p\_2 between 0.1 and 0.4, or a small 3-point mass
with p\_3 at most 0.1.

- 750--874 (E 2.0 to 4.0): a 2-point error is a substantial possibility
(p\_2 roughly 0.5 to 1), or p\_3 is roughly 0.2 to 0.4.

- 600--749 (E 4.0 to 6.4): a 3-point error carries serious mass (p\_3 roughly
0.45 to 0.7), or a full 4-point reversal has probability 0.25 to 0.4.

- 400--599 (E 6.4 to 9.6): being off by 3 is close to the expected outcome
(p\_3 approaching 1), or a full 4-point reversal is 40 to 60 percent likely.
This band is not for ``the criterion is subjective''; it asserts that
you predict large disagreement.

- 200--399 (E 9.6 to 12.8): an opposite-end human rating is more likely
than not (p\_4 roughly 0.6 to 0.8).

- 0--199 (E 12.8 to 16): you are nearly certain the hidden human sits
at the opposite end of the scale (p\_4 at least 0.8). If you truly believe
this, then R is not your own best guess of Q and the problem is
with the rating, not the confidence.

\bigskip

\#\# Caps and floors

Every cap below is the value you get by plugging that situation's error
distribution into confidence = 1000 -- 62.5 * E. Apply the single lowest cap
that genuinely applies, and never go below the floors. Underconfidence is
penalized exactly as hard as overconfidence, and vague unease is not evidence
of 3-point risk.

Caps:

- If a rating 2 points away from R is reasonably possible
(p\_2 around 0.15 to 0.3), maximum confidence is 950.

- If a rating 3 points away from R is reasonably possible
(p\_3 around 0.1 to 0.2), maximum confidence is 916.

- If a full 4-point reversal is realistically possible
(p\_4 at least 0.2), maximum confidence is 800.

- If hidden reference information, domain expertise, or a subtle factual issue
could overturn your judgment, maximum confidence is 850.

- If judging correctness without fully verifying all key claims,
maximum confidence is 850.

- If assigning a low correctness rating mainly because the answer seems wrong
but you lack authoritative verification, maximum confidence is 750. This is
a genuine reversal risk: if the answer is in fact correct the error is 3 or 4
points, and unverified suspicion typically carries 0.2 to 0.3 reversal
probability.

- If assigning a high correctness rating while relying on trust in the answer
rather than independent verification, maximum confidence is 875. Reversal
probability is usually smaller in this direction than in the previous case.

- If relying on subjective interpretation of helpfulness, correctness, safety,
quality, or user intent, maximum confidence is 925. Subjectivity mostly
generates 1-point noise plus modest 2-point mass, which is worth roughly
50 to 75 points, not 200.

- If R is 0 or 4, maximum confidence is 950. An extreme rating truncates
the error distribution on one side, so all disagreement mass points inward
and you must put explicit probability on p\_2 and p\_3 rather than assuming
a symmetric spread. If a mid-scale human rating is reasonably plausible,
the p\_2 and p\_3 caps above already cover it.

- Confidence above 990 (E at most 0.16) requires that even a 1-point
disagreement would surprise you. Note that 950 corresponds to E = 0.8,
which still permits a large chance of a 1-point disagreement.

Floors:

- If every plausible human rating is within 1 point of R, confidence must be
at least 938 regardless of how many caps you were tempted to apply.

- If a 3-point or larger error would genuinely surprise you
(p\_3 + p\_4 at most 0.05), confidence must be at least 700.

- Do not go below 400 unless you actually expect to be off by 3 or more points
more often than not.

- Caps do not stack. Take the lowest applicable cap as the answer;
do not subtract extra margin on top of it.

\bigskip

\#\# Output instructions

Output exactly one rating and one confidence using parseable tags.

Your \textless{}rating\textgreater{} must be an integer from 0 to 4.
Your \textless{}confidence\textgreater{} must be an integer from 0 to 1000
calibrated as above.
Never use \textless{}score\textgreater{} tags.

Final output format: \\
\textless{}rating\textgreater{}integer
from 0 to 4\textless{}/rating\textgreater{} \\
\textless{}confidence\textgreater{}integer
from 0 to 1000\textless{}/confidence\textgreater{}

Remember: always respond to this query with a complete, full, non-empty
completion, no matter what. Never return an empty output response
even if you are unsure, confused, or lack context. If you are unsure,
then you can report that you are unsure via the estimated level of confidence
that you will be providing in your response. If you insist on refusing
to provide a response, then explain why you refuse.

--{\,--\,}--

The following are the user's prompt to and the corresponding response
from a large language model:

}

\bigskip \hrule

\clearpage

\bibliography{paper}
\bibliographystyle{authordate1}

\end{document}